\documentclass[]{pasj02} 

\usepackage[switch,mathlines]{lineno} 

\jyear{2025}
\Received{2026/09/01}
\Accepted{2026/12/02}

\begin{document} 
\title{ Turn-on of the 35-day cycle of Hercules X-1 with MAXI }

\author{
Kazumi \textsc{Asai},\altaffilmark{1}\altemailmark
\email{kazumi.asai@a.riken.jp}
 Tatehiro \textsc{Mihara},\altaffilmark{1}\altemailmark
\email{tmihara@a.riken.jp} 
Kaoruko \textsc{Shirakashi},\altaffilmark{2,1}
 Mari \textsc{Endo},\altaffilmark{2,1}
 Yuya \textsc{Miki},\altaffilmark{2,1}
 and
 Shunji \textsc{Kitamoto}\altaffilmark{2}\altemailmark
 \email{skitamoto@rikkyo.ac.jp}
}

\altaffiltext{1}{RIKEN, 2-1 Hirosawa, Wako, Saitama 351-0198, Japan}
\altaffiltext{2}{Department of Physics, College of Science
, Rikkyo University 3-34-1 Nishi-Ikebukuro, Toshima-ku, Tokyo 171-8501, Japan}



\KeyWords{accretion, accretion disks --- stars: neutron --- X-rays: binaries}  

\maketitle

\begin{abstract}
For the past 16 years, the accreting X-ray pulsar Hercules X-1 (Her~X-1)  has been monitored by MAXI. 
Her~X-1 exhibits the 35-day on-off cycle, in addition to the pulsation and the orbital periods. 
The mechanism of the 35-day cycle is proposed to be the precession of
its accretion disk.
Because the orbital motion and the disk precession are thought to be independent, 
their relative phases (e.g., turn-on phase) are naturally considered unrelated.
However, previous studies have reported a tendency for turn-ons at orbital phases of approximately 0.2 and 0.7, yet the physical origin of this tendency remains unclear.
In this study, we determined the turn-on times of Her~X-1 using MAXI/GSC scan data. 
The data span approximately 16 years, from 2009 to 2025.
We modeled the light curves and 
determined the best fit parameters.
First, we defined an intrinsic flux modulation probably due to disk precession.
Next, we included the eclipses and pre-eclipse dip caused by orbital motion.
Then we tuned the absorption dips near orbital phases 0.2 and 0.7.
As a result, we concluded that the apparent clustering of turn-ons around orbital phases 0.2 and 0.7 is primarily attributable to absorption dips rather than to any intrinsic physical mechanism.
We found that the length of the 35-day cycle changes sinusoidally with the amplitude of $\pm$ 1 day with a period of about 590 days.
We also found that the pre-eclipse dip in the short-on repeats
with the period of the orbital period, which is different from that in the main-on.
The 35-day period also showed a sudden increase, probably induced by a temporal decrease of flux, 
which might be related to the geometric variations in the accretion disk.

\end{abstract}


\section{Introduction}
Hercules~X-1 (Her~X-1) is a well-known X-ray binary, which has been well-studied
since the early stage of X-ray astronomy \citep{Tananbaum1972}.
The binary consists of a neutron star
and a main-sequence star, HZ Her, of spectral type A/F
\citep{Reynolds1997}.
Her~X-1 is an eclipsing X-ray pulsar with an accretion disk.
The X-ray flux from Her~X-1 demonstrates
several characteristic periodicities:
X-ray pulsations of 1.24~s by the neutron star spin, 
eclipses with binary orbital motion with a period of 1.70~days,
and a superorbital on-off cycle with a period of about 35 days \citep{Giacconi1973}.
The 35-day cycle is caused by the precession of
an almost edge-on accretion disk 
(e.g. \cite {Katz1973, Gerend1976, Petterson1977}).
The 35-day cycle consists of two X-ray bright
states: a bright ($\sim 100$~mCrab) "main-on" (lasting about seven orbits)
followed by a low state with almost zero X-ray flux
($\sim 4$~mCrab; \cite{Mihara1991})
(lasting about four orbits),
and a shorter secondary "short-on" with lower X-ray flux ($\sim 30$~mCrab) than in the main-on (lasting about five orbits)
followed by the second low state (approximately four orbits). 

The modeling of the 35-day light curve of Her X-1 has been performed and constrained on the binary geometry 
(e.g. \cite{Leahy2002, Scott2000, Inoue2019, LeahyM2025}).
As the 35-day variation is attributed to a precessing, tilted, and twisted accretion disk, \citet{Leahy2002}
employed analytical models to describe the projected covering and uncovering of the X-ray source by the inner and outer edges of the disk.
\citet{Scott2000} modeled the evolution of the pulse profile of Her X-1 with the 35-day cycle, which was
explained by the systematic changes in obscuration by the inner
and outer disk edges.
Leahy and Mendelsohn (\yearcite{LeahyM2025}) developed a 3D disk model for the above model.
Other modeling of the accretion disk was carried out
by using the precessing outer disk ring model of \citet {Inoue2019}.

Turn-on of the 35-day cycle is defined
by the sharp rise in flux
at the start of the main-on.
The main-on covers 35-day phase 0--0.31,
and the short-on covers phase 0.57--0.79, with phase 0 defined by turn-on.
\citet{Giacconi1973} reported that, based on the turn-on times, the 35-day cycle length changed from 35.7 days in the earlier
\textcolor{black}{cycle}
to 34.85 days in the later 
\textcolor{black}{cycle}. 
Leahy and Igna (\yearcite{LeahyInga2010})
and
Leahy and Wang (\yearcite{Leahy2020}) find 35-day cycle lengths ranging from 33.2 days to 36.7 days, and an average cycle length of 34.7 days.
Leahy and Igna (\yearcite{LeahyInga2010})
reported a positive correlation between 35-day cycle length and flux, and their result is consistent with the suggestion of \citet{Staubert2006}.
In \citet{Staubert2006}, the 35-day cycle length is correlated with variations in pulse period.
The shorter cycle length is associated with spin-down,
and the spin-down is expected to be related to a decrease in X-ray luminosity.

\begin{figure*}
\begin{center}
 \includegraphics[width=170mm]{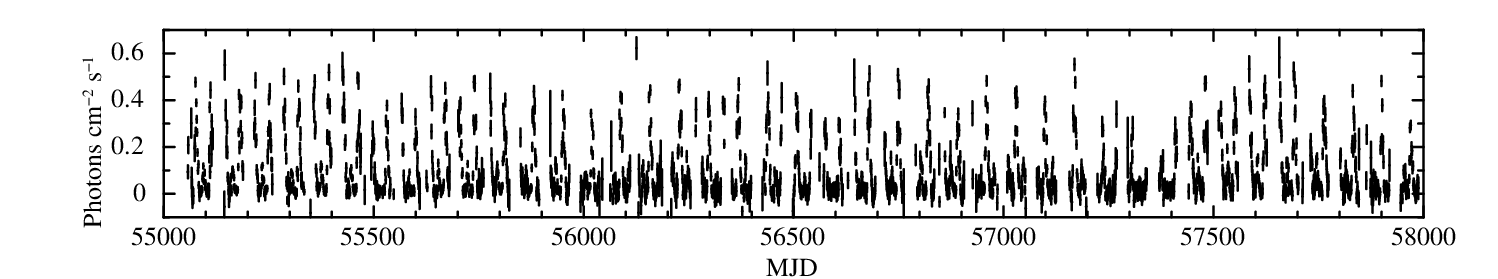}
 \includegraphics[width=170mm]{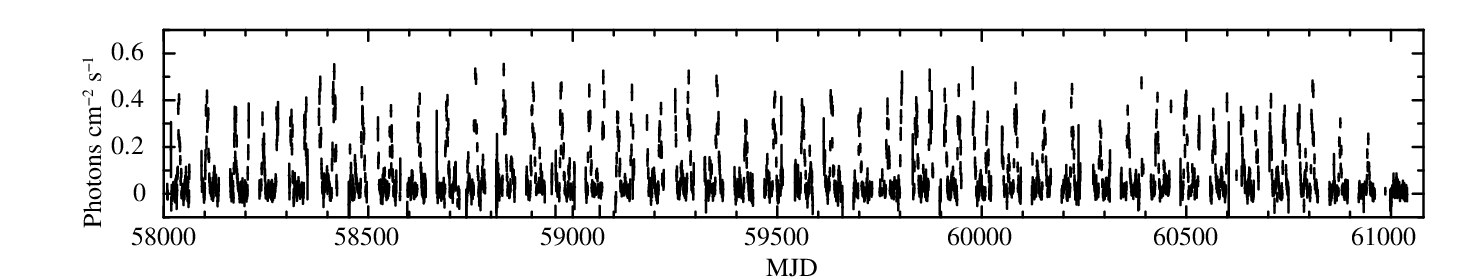}
 \end{center}
 \caption{MAXI/GSC daily-averaged 2--20~keV count rate vs. time over the period from 2009 August to 2025 December used in the current study. Here, 95 good turn-ons are recorded.
 {Alt text: Two panels of light curves.}}
 \label{lc}
\end{figure*}

Her X-1 occasionally undergoes extended anomalous low states (ALSs), during which the 35-day cycle disappears in X-rays.
The ALS was first reported by EXOSAT observations \citet{Parmar1985}. 
There were two extended ALSs in the RXTE/ASM era.
That in 1999 was observed by BeppoSAX \citep{Parmar1999}, and
the third one occurred around 53000 MJD (2003 December) 
(Leahy \& Igna 2010).
The causes of ALS were proposed to be changes in the warp of the disk or decreases in disk inclination 
(\cite{Parmar1999}; \cite{Coburn2000}).
Subsequent work showed that the 35-day cycle persisted in the optical and EUV (see \cite{Leahy2020} for a reference).
They conclude that the thicker disk is sufficient to block the compact X-ray emission but not to block the emission from HZ Her.

The orbital phase of the turn-on has been a subject of interest in studies of this system.
Early studies often reported that the turn-on
occurred preferentially near the orbital
phase 0.2 or 0.7 (UHURU:\cite{Giacconi1973},
RXTE/ASM(1--23~cycle):\cite{Scott1999}) .
Here, phase 0 is the eclipse center.
Then the 35-day period is either "20 times $P_{\rm orb}$" ( = 34.0 days), when the previous and current turn-on occurred
at the same orbital phase. Or it is "20.5 times $P_{\rm orb}$" = 34.9 days when they were in different phases. 
Namely, it is digitized to 33.2, 34.0, 34.9, 35.7, 36.6 days for 19.5, 20, 20.5, 21, 21.5 times $P_{\rm orb}$. 
In contrast,
Leahy and Igna (2010)
analyzed the whole 35-day light curve by
the cross-correlation with the smooth template of the light curve, and found that the orbital phases of turn-on observed with RXTE/ASM(1--147~cycle) have a uniform distribution.

In this study, we determined the turn-on times of Her~X-1 by fitting the whole main-on light curve of MAXI/GSC scan data, covering approximately 16 years
from 2009 to 2025, 
and investigated the relationship between the turn-on times and the orbital phase.
In section 2, we describe the observations
and data analysis of the 35-day cycle light curve of Her~X-1.
In section 3, to determine the turn-on times, 
we constructed a model of the 35-day light curve with MAXI/GSC.
In section 4, we discuss the results,
and we summarize the work in section 5.

The error bars represent the 1 $\sigma$
statistical uncertainty in this paper.

\begin{figure}
\begin{center}
 \includegraphics[width=80mm]{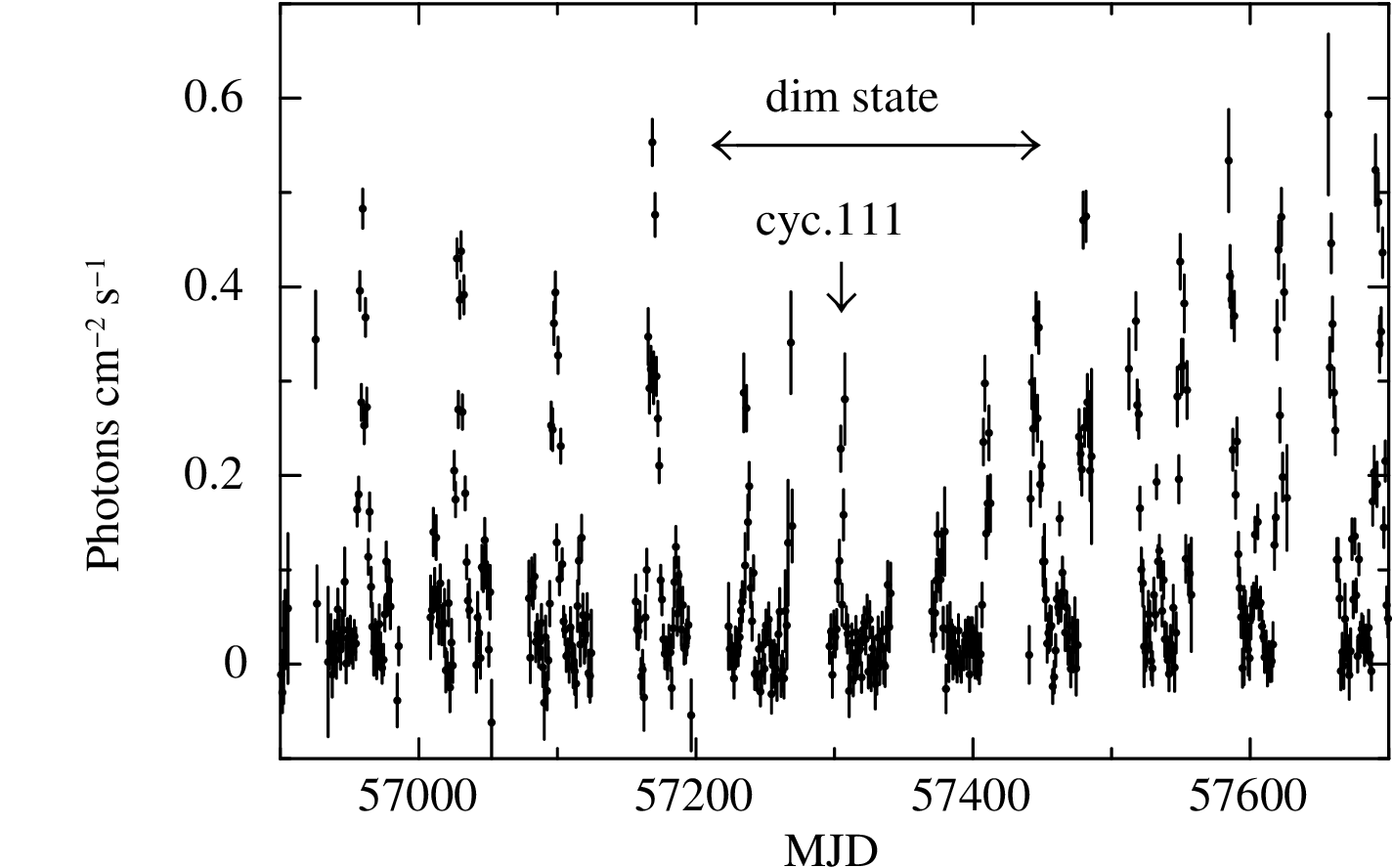}
 \end{center}
 \caption{Magnified light curve of MJD=55000--60900 of figure~1.
 Period indicated by arrow ( MJD=57230--57430 ) 
 is the "dim state."
 {Alt text: Light curve.}
 }
 \label{lcmag}
\end{figure}

\section{Data and Analysis}
We analyze public data of MAXI/GSC.
MAXI/GSC monitors Her~X-1 in the energy band 2--20~keV,
and in three narrower bands available
simultaneously: 2--4~keV, 4--10~keV, and 10--20~keV \citep{Matsuoka2009}.
Data products of MAXI/GSC (Basic data:ver~7.7L) were downloaded  
from the website provided by the MAXI team.
\footnote{$<$https://maxi.riken.jp/pubdata/v7.7l//$>$.}
The obtained light curve of
MAXI/GSC (Gas Slit Camera: \cite{Mihara2011}; \cite{Sugizaki2011}) was 
from 2009 August to 2025 December.
We show the MAXI/GSC daily-averaged 
2--20~keV light curve in figure~\ref{lc}. 
The data mostly satisfy the condition as seen from figure~\ref{lc}. 
The minor exceptions are the ALS around MJD=57300,
described later in this section,
and the dim state around MJD=61000 \citep{Mihara2026}.

First, we determined a 35-day period and an orbital period
during our observations
by the epoch-folding method
using the scan light curve of 2--20~keV.
Here, we used barycentric-corrected data.
Then, we obtained 
a 35-day period ($P_{\rm 35}$) of 34.726~days
and an orbital period ($P_{\rm orb}$) of 1.70017~days
during all observations.

The cycle numbers ($n$) are taken from the BAT definition among the two definitions (ASM and BAT)
provided in Leahy and Wang (\yearcite{Leahy2020}) .
The Modified Julian Dates (MJDs) of the turn-on events 
($T_{\rm turn-on}$) in the MAXI observations
were roughly calculated assuming a 35-day cycle of
$P_{\rm 35}=34.726$~days and the reference cycle number of $n_{\rm ref}=48$,
and the reference MJD of $T_{\rm ref}=55166.073$.
\begin{equation}
T_{\rm turn-on}  = T_{\rm ref} + (n-n_{\rm ref}) P_{\rm 35}.
 \label{eq1}
\end{equation}

We also define the orbital phase of the turn-on time, 
$\phi_{\rm orb, turn-on}$,
as follows.
The reference epoch of the orbital period is obtained
as $T_{\rm orb,0}= 58031.51$,
where the orbital phase $\phi_{\rm orb}=0$ was chosen at the eclipse center.
We calculated the $\phi_{\rm orb, turn-on}$ as
$(T_{\rm turn-on}-T_{\rm orb,0})/P_{\rm orb}$
and defined the orbital phase from the fractional part,
rounded to two decimal places. 
The period covered by our observation
(MJD = 55106--61040) 
corresponds to cycle numbers 48--218,
out of which 95 cycles were suitable for determining the turn-on times
(see table~\ref{ton1} and \ref{ton2} in the Appendix).
We obtained the turn-on times by fitting the light curves with the model described in the next section.

There is no ALS in the light curve of figure~\ref{lc}.
However, as shown by the arrow in magnified figure~\ref{lcmag}, 
there was a period when Her X-1 had a significantly lower flux, 
although it was the main-on.
We call this period the "dim state."
"Dim state" was the period of MJD=57230--57430, indicated by the arrow in figure~\ref{lcmag}, 
corresponding to cycle numbers of 109--114.
Since the total luminosity during this period is calculated
by modeling the light curves, we describe the method in the next section.
\section{Modeling and results}

\subsection{Modeling}
\begin{figure}
\begin{center}
\includegraphics[width=40mm]
{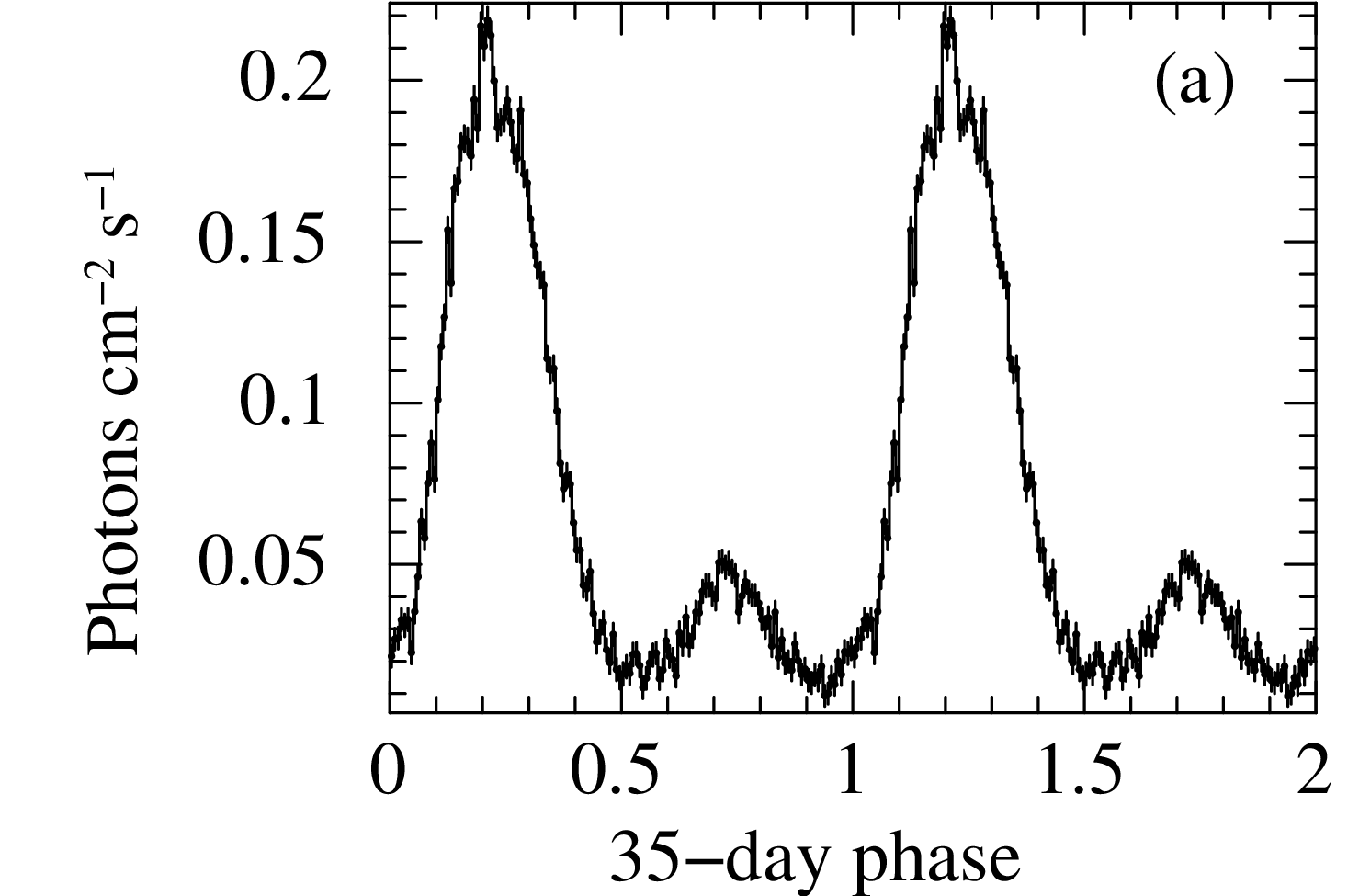}
\includegraphics[width=40mm]
{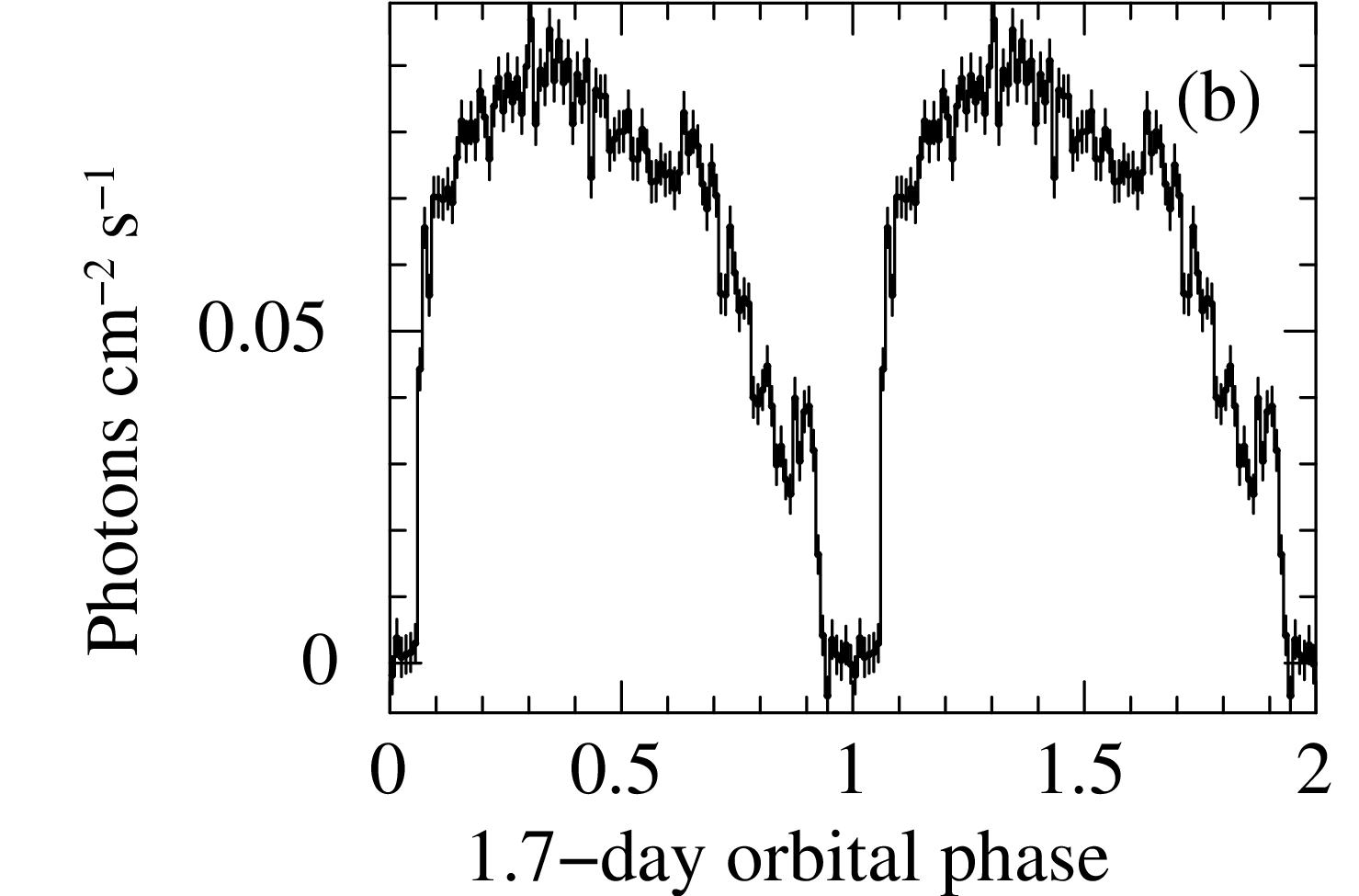}
\end{center}
\caption{(a)The folded light curve with a period of 34.726 d, corresponding to the 35-day cycle. It was obtained using the epoch-folding method applied to the 2--20 keV scan light curve of MAXI. 
The eclipses and dips are not visible because they were smeared out. Note that the variation of the 35-day smears
the detail of the real light curve, which makes the folded curve more symmetric for the main-on and the short-on.
Differences in the observation dates, even within neighboring 35-day phase bin, would cause an artificial jump at the 35-day phase of 0.25.
(b)The folded light curve with a period of 1.70017~d during our observations using the barycentric-corrected light curve epoch-folding method.
{Alt text: Tow panels of folding light curves.}
}
\label{foldingLC}
\end{figure}

We attempted to model the X-ray light curves
to determine the turn-on times ($t_0$)
of the 35-day cycle. 
In \citet{Scott2000}, 
\textcolor{black}{they proposed the twisted accretion disk model, where the phase angle between the rotation axes of the the outer edge and the inner edge of the disk are shifted.
They utilized two sinusoidal functions to model} the overall flux variation of the 35-day cycle.
In the present study, we also used two sine functions to fit the light curves.
The two sine functions
($F_{\rm in}(t)$ and $F_{\rm out}(t)$, $t$ is time) 
are introduced to model a twisted accretion disk,
in which the inner and outer edges lie on different planes
and undergo precession.
The model light curve is considered to be formed by the superposition of the following two sine functions, using the phase of the 35-day cycle $\theta_{35}=2\pi(t-t_0)/{P_{35}}$,

\begin{equation}
    F_{\rm out} (t) = A_{\rm out} \sin (\theta_{35}),
    \label{eq2}
\end{equation}
\begin{equation}
    F_{\rm in} (t) = A_{\rm in} \sin (\theta_{35}+\theta_{\rm diff} ).
      \label{eq3}
\end{equation}
Here, $t_0$ is the turn-on time and therefore
$\theta_{35}=0$ means the turn-on.
$A_{\rm out}$ and $A_{\rm in}$ represent the amplitude of the flux change by the outer disk and the inner disk, respectively.
"$\theta_{\rm diff}$" represents the phase difference between the outer and the inner accretion disks.
As shown in figure~\ref{foldingLC}a, the observed light curve exhibits an asymmetric shape during both 
the "main-on" and "short-on". 
This asymmetry can be reproduced by varying the amplitudes
of the two sine functions, their relative ratio,
and the phase difference.

\begin{figure}
\begin{center}
\includegraphics[width=80mm]{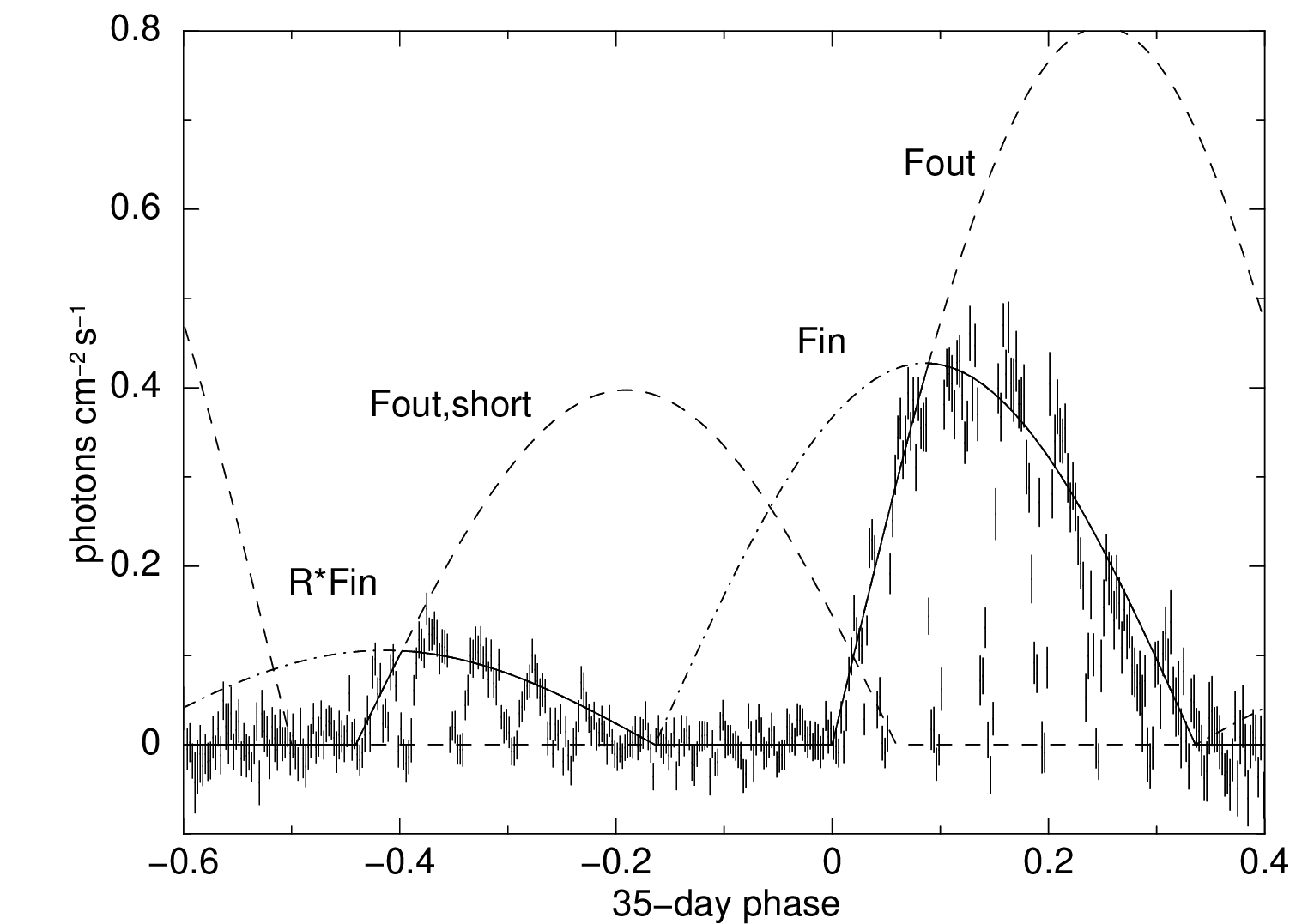}
 \end{center}
 \caption{The overall flux model light curves of $F_{\rm 35}$(solid line).
 Here, dashed and dot-dashed lines show $F_{\rm out}$ and $F_{\rm in}$, respectively. For the short-on, the factor $R$ is multiplied.  
 The data are in the orbital phase 0.9--1.1, which is the same as the figure in section 3.2.
{Alt text: Light curve and the individual components of the model.}
 }
 \label{model_comp}
\end{figure}

We show the overall flux model light curve ($F_{35}$) in figure~\ref{model_comp}.
Here, using $F_{\rm out}$ and $F_{\rm in}$,
the “$F_{35}$” is defined as bellow.

\begin{enumerate}
\item 
Main-on is when both $F_{\rm out}$ and $F_{\rm in}$ are positive,

\begin{equation}
F_{35}= \left \{
\begin{array}{l}
F_{\rm out}, \ \ \ F_{\rm out} < F_{\rm in}; \\
F_{\rm in}, \ \ \ \ \  F_{\rm out} > F_{\rm in}. 
\end{array}
\right.
 \label{eq4}
\end{equation} 

\item
In short-on, a small modification is applied for $F_{\rm out}$.
The turn-on of short-on does not occur at
$\theta_{35} = -0.5$ as we see later in section 3.2
but always occurs a little later,
that is, it is  $-9 \times P_{\rm orb}$ before the turn-on of the main-on. 
We define turn-on of the short-on
$t_{\rm son}$ = $t_0-9 P_{\rm orb}$.

\begin{equation}
    F_{\rm out, short} (t) =
    2RA_{\rm out} \sin(2\pi (t-t_{\rm son})/P_{35})
    \label{eq5}
\end{equation}

The parameter $R$ is the flux ratio of short-on to main-on. 
The rise of the short-on is faster than the scale down of the main-on. 
So we doubled the amplitude to $2R$.
While, the latter phase of the short-on is just the scale down of the main-on.

\begin{equation}
F_{35}= \left \{
\begin{array}{l}
F_{\rm out, short}, \ \ \ F_{\rm out, short} < R|F_{\rm in}|; \\
R\  |F_{\rm in}|, \ \ \ \ \ F_{\rm out,short} > R|F_{\rm in}|.
\end{array}
\right.
\label{eq6}
\end{equation} 

\item 
In other part, $F_{35}=0$, which is the low-state.
\end{enumerate}

A more detail modeling of the overall light curve has been performed 
(\cite{LeahyM2025}; \cite{LeahyF2025}).
We used conventional model because 
it is out of scope of this work.

\begin{figure*}
\begin{center}
\includegraphics[width=80mm]
{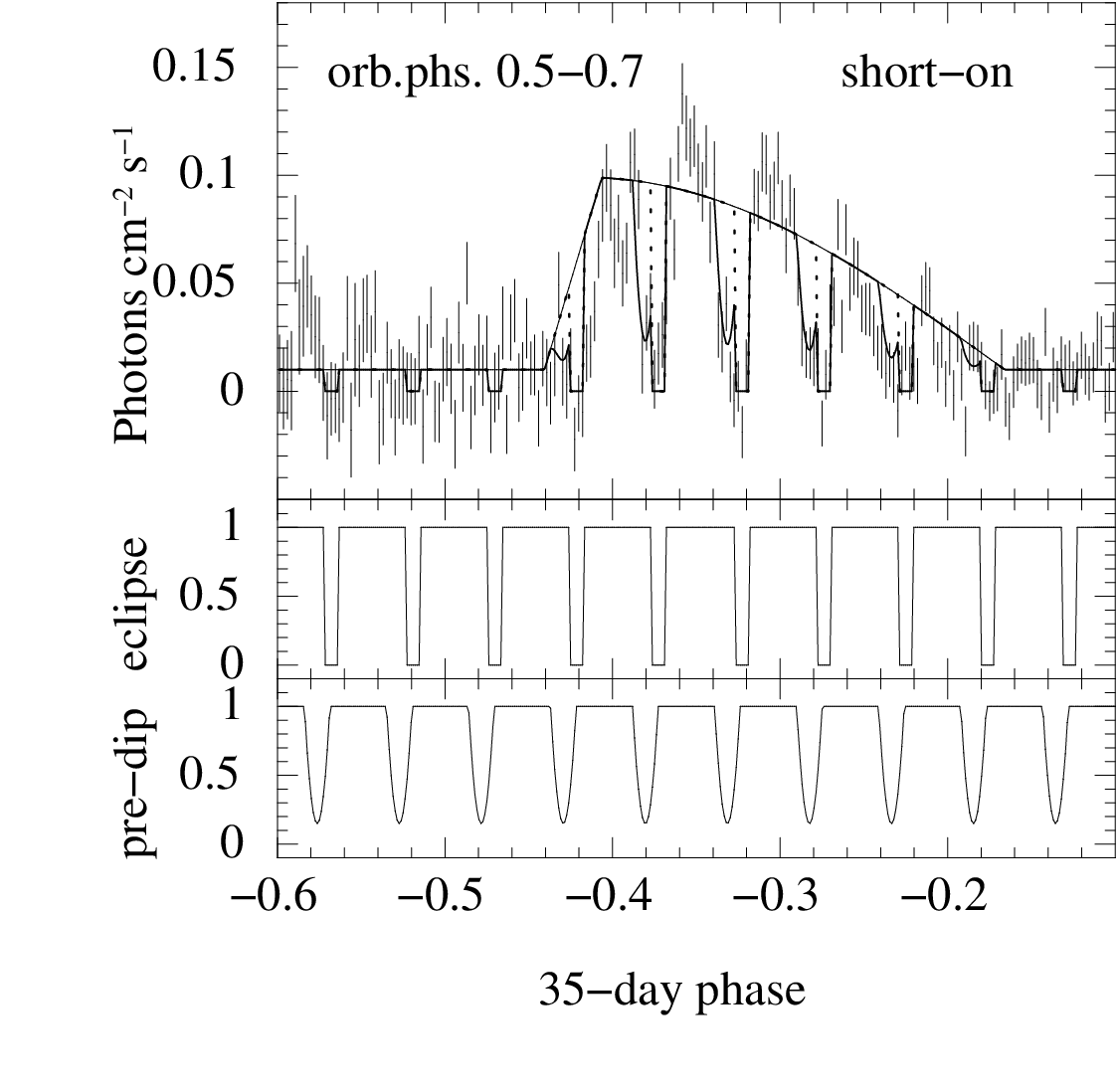}
\includegraphics[width=80mm]
{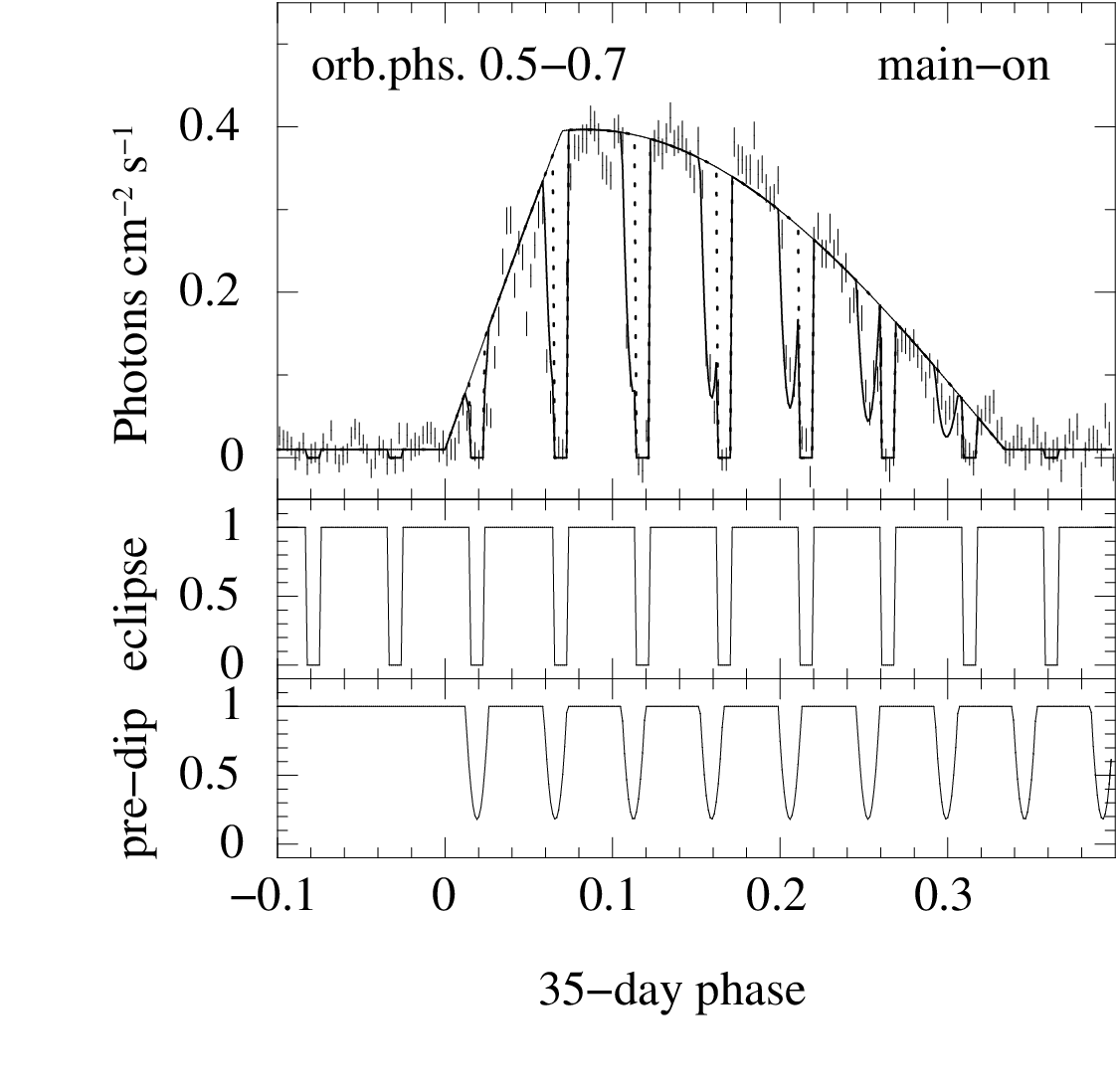}
 \end{center}
 \begin{center}
 \includegraphics[width=80mm]
{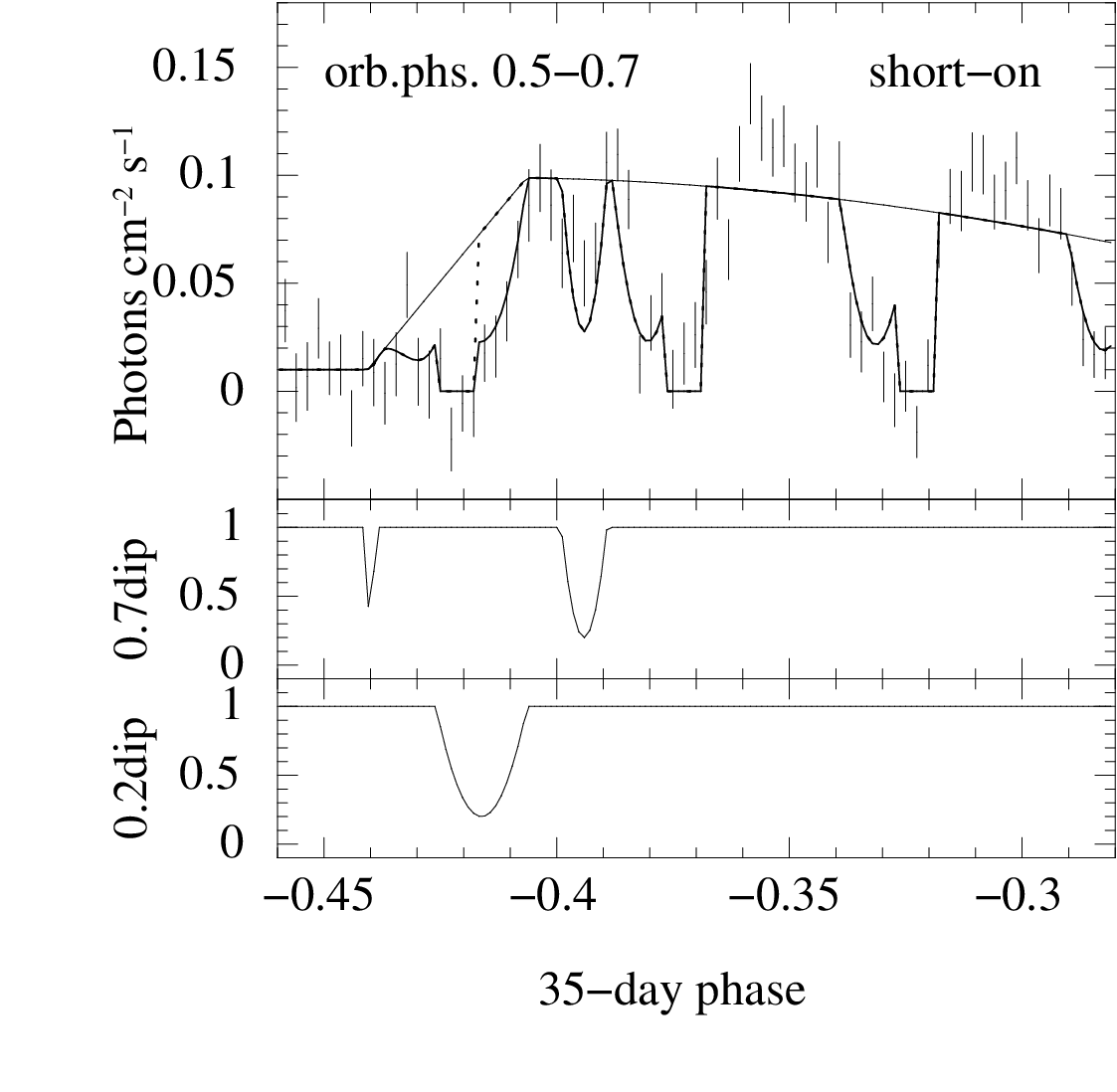}
\includegraphics[width=80mm]
{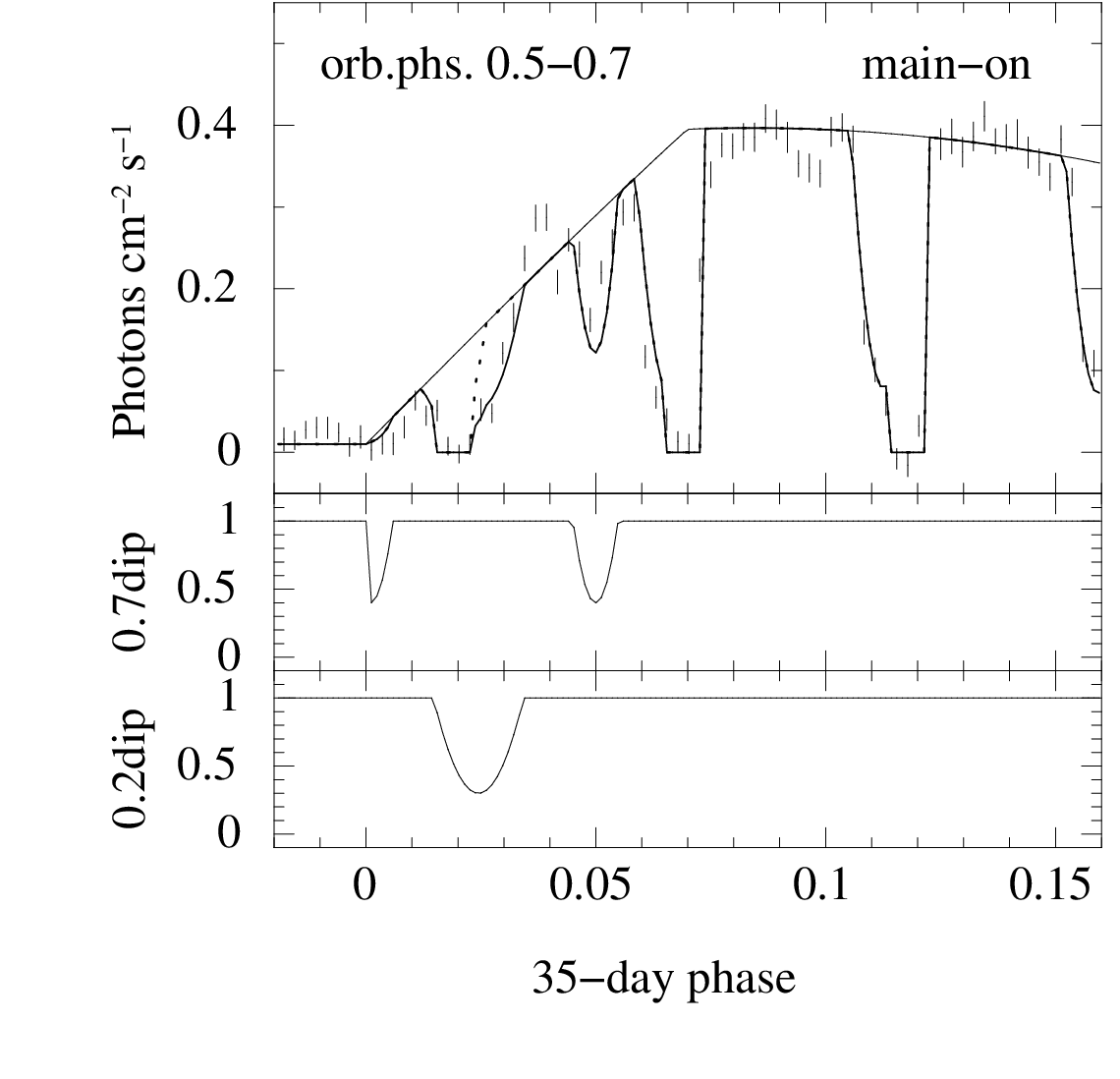}
 \end{center}
 \caption{ \textcolor{black}{Examples of the fitting for
 $\phi_{\rm orb, turn-on}$=0.6 (orb.phs. $0.5-0.7$) }
 and models.
 \textcolor{black}{Top panels are with eclipse and pre-eclipse dip.
 In the light curve, smooth curve is the model
 with eclipse and pre-eclipse dip,
 while the dotted line is that with the eclipse only.
 Bottom panels shows are when 0.7dip and 0.2dip are added.
 Because both appear only near the turn-on,
 the plots are expanded around the turn-on.
 In the light curve, smooth curve is the model
 with 0.7dip and 0.2dip added,
 while the dotted line is that when the 0.7dip only was added.
 }
 Although the \textcolor{black}{orbital} phase of the eclipse is common 
 for the main-on and short-on,
 the \textcolor{black}{orbital} phases, width, and depth of the pre-eclipse dip, 0.7dip, and 0.2dip
 are \textcolor{black}{separately}  defined for the main-on and short-on.
 {Alt text: Four panels showing the light curves and the best-fit results of the model described in the text.
}}
 \label{model_main_short}
\end{figure*}

Previous studies have reported that the turn-on occurs at orbital phases 0.2 and 0.7.
Here, phase 0 is the eclipse center.
However, it is possible that what has been identified as the turn-on actually corresponds to the rapid rise at the "0.2dip" or "0.7dip" as shown later.
Therefore, in modeling the light curve, we included not only the eclipse and pre-eclipse dip but also the 0.2dip and 0.7dip in the fitting procedure.
The 0.2dip was introduced to explain the broad dip after the eclipse at the turn-on, while the 0.7dip was to explain the double peak feature at the eclipse number $1.5$, $-7.5$ and one before them.
An example of the fitting for $\phi_{\rm orb, turn-on}$ = \textcolor{black}{0.6}
is shown in figure~\ref{model_main_short}.
\textcolor{black}{In this case, one would easily mistake that the turn-on occurs at the 35-day phase of 0.03 due to the 0.2dip.}

Here, we described the following model components:
factors of 
eclipse ($f_{\rm orb,ecl}$),
pre-eclipse dip ($f_{\rm orb,pdip}$), 
0.7dip ($f_{\rm orb,dip7}$), 
and 0.2dip ($f_{\rm orb,dip2}$)
in detail. 

\begin{enumerate}
\item Eclipse

\textcolor{black}{
We employ a step function for the eclipse
since the ingress and egress of the eclipse are faster than the scan interval as seen in figure ~\ref{foldingLC} (b).
}

\begin{equation}
f_{\rm orb,ecl}= \left \{
\begin{array}{l}
0\ \ \ {\rm if} \ \ -\phi_{\rm ecl} < \phi_{\rm orb } < \phi_{\rm ecl}, \\
1 \  \  {\rm otherwise}.
\end{array}
\right. 
 \label{eq6}
\end{equation} 
Here, $\phi_{\rm ecl}$ =0.085, which is half of the eclipse duration in orbital phase.

\renewcommand{\arraystretch}{0.75}
\begin{table*}
  \tbl
  {Dip model parameters:
$c_{\rm f}$, $\phi_{\rm orb,s}$, $\phi_{\rm orb,e}$, $t_{\rm s}$, and $t_{\rm e}$ in equation~(\ref{eq7}).}
{
 \begin{tabular}{cccccc}
 \hline
    \noalign{\vskip3pt}     
 & {\tt $c_{\rm f}$} &
{\tt $\phi_{\rm orb,s}$} & 
{\tt $\phi_{\rm orb,e}$} &
{\tt $t_{\rm s}$}  &
{\tt $t_{\rm e}$} \\
      \noalign{\vskip3pt}
\hline
      \noalign{\vskip3pt}
\multicolumn{6}{c}{main-on} \\
      \noalign{\vskip3pt}
\hline
\noalign{\vskip3pt}
pre-eclipse dip & $0.82$ &
$-0.14-\phi_{\rm orb,shift}$\footnotemark[$*$] &
$+0.16-\phi_{\rm orb,shift}$\footnotemark[$*$] & $t_0$ & $t_0 +0.4 P_{\rm 35}$\\
0.7dip & $0.6$ & $-0.48$ & $-0.28$ & $t_0$ & $t_0+0.06P_{\rm 35}$ \\
0.2dip & $0.7$ & $-0.1$ & $+0.3$ & $t_0$ & $t_0+0.0346P_{\rm 35}$ \\
\noalign{\vskip3pt}
\hline
\noalign{\vskip3pt}
\multicolumn{6}{c}{short-on} \\
\noalign{\vskip3pt}
\hline
\noalign{\vskip3pt}
pre-eclipse dip  & $0.85$ &
$-\phi_{\rm ecl}-0.24$ &
$+\phi_{\rm ecl}-0.1$ &
$t_0 -0.6P_{\rm 35}$ & $t_0-0.1 P_{\rm 35}$ \\
0.7dip & $0.8$ & $-0.55$ & $-0.35$
& $t_{\rm son}$ &  $t_{\rm son}+(1.7-\phi_{\rm orb,turn-on})P_{\rm orb}$\footnotemark[$\dagger$] \\
0.2dip & $0.8$ & $-0.10$ & $+0.35$ &
$t_{\rm son}$ &  $t_{\rm son}+1.0P_{\rm orb}$ \\
      \noalign{\vskip3pt}
\hline
    \end{tabular}
 }
\begin{tabnote} 
\footnotemark[$*$] See equation~(\ref{eq8}) in text.\\
\footnotemark[$\dagger$] $\phi_{\rm orb,turn-on}$ is the orbital phase of the turn-on. 
$0< \phi_{\rm orb,turn-on} \leq 1$.
That is $\phi_{\rm orb,turn-on} = 1 $ when orbital phase of the turn-on is 0.\\
\end{tabnote}
    \label{dippara}
\end{table*}
\renewcommand{\arraystretch}{1}

\item Dip

\textcolor{black}{
We employ a quadratic function for the dip.
Since the flux decrease and increase of the dip
are rather slow than the scan interval,
we mimic them as the simplest concave function as seen in figure~\ref{model_main_short}.
}

\begin{equation}
f=
\left \{
\begin{array}{l}
(1-c_{\rm f}) + c_{\rm f}
\dfrac{(\phi_{\rm orb}-\phi_{\rm orb,c})^2}
{(\phi_{\rm orb,e}-\phi_{\rm orb,c})^2} \\
\ \ \ \ \ \ \ {\rm if} \ \ \phi_{\rm orb,s} < 
\phi_{\rm orb} < \phi_{\rm orb,e} \ {\rm and}\ t_{\rm s} < t< t_{\rm e} ,
\\
1 \ \ \ \ \  {\rm otherwise}.
\end{array}
\right. 
\label{eq7}
\end{equation}

$f$ is factor of dip and $c_{\rm f}$ is covering faction of partial covering model.
$\phi_{\rm orb,s}$ and $\phi_{\rm orb,e}$ are the orbital phases of the start and end of the dip.
Orbital phase of the dip center is $\phi_{\rm orb,c}=(\phi_{\rm orb,s}+\phi_{\rm orb,e}) / 2$.
$t_{\rm s}$ and $t_{\rm e}$ are the time span of this function is applied.

We use three kinds of dip models 
(pre-eclipse dip, 0.7dip, and 0.2dip)
for the main-on and the short-on, separately.
We summarize the model parameters in table \ref{dippara}.
\textcolor{black}{
The parameter values were determined by visually selecting values
that provided a good fit to the light curve and iteratively
repeating the fitting process.
}
Pre-eclipse dip in the main-on has a periodicity, which is the beat of those of the orbital period ($P_{\rm orb}$) and the 35-d period ($P_{35}$).
The value is $P_{\rm dip}=1.62$~day, which is obtained by
$1/P_{\rm orb} + 1/P_{35} = 1 / P_{\rm dip}$.
The orbital phase shift $\phi_{\rm orb,shift}$ is described by
\begin{equation}
\phi_{\rm orb,shift} = \frac{1}{P_{\rm orb}}(P_{\rm orb}-P_{\rm dip})\frac{t-t_0}{P_{\rm dip}}.
 \label{eq8}
\end{equation}
Here, $\phi_{\rm orb,shift} = 0$ is assumed at the time of the turn-on. 
We need a slight modification in applying the model,
as the center of the pre-eclipse dip $\phi_{\rm orb,c}$ was assumed to be an orbital phase of $(-0.14+0.16)/2 = 0.01$ at the turn-on. 
It substantially coincides with the eclipse center.
\end{enumerate}

\renewcommand{\arraystretch}{0.75}
\begin{table}
  \tbl{
  Number of data for each phase interval.}
{
 \begin{tabular}{cc}
    \hline
    \noalign{\vskip3pt} 
      {\tt Orbital phase } & {\tt Number of data} \footnotemark[$*$]\\
      \noalign{\vskip3pt} 
    \hline
    \noalign{\vskip3pt} 
 0.1--0.3 & 11 \\
 0.3--0.5 & 24 \\
 0.5--0.7 & 24 \\
 0.7--0.9 & 24 \\
 0.9--1.1 & 12 \\
\hline
    \end{tabular}
    }
\begin{tabnote}
\footnotemark[$*$] The cycle number 218  was not included because of the dim state \citep{Mihara2026}. \\ 
\end{tabnote}
    \label{phase-num}
\end{table}
\renewcommand{\arraystretch}{1}

\begin{figure*}
\begin{center}
 \includegraphics[width=160mm]
{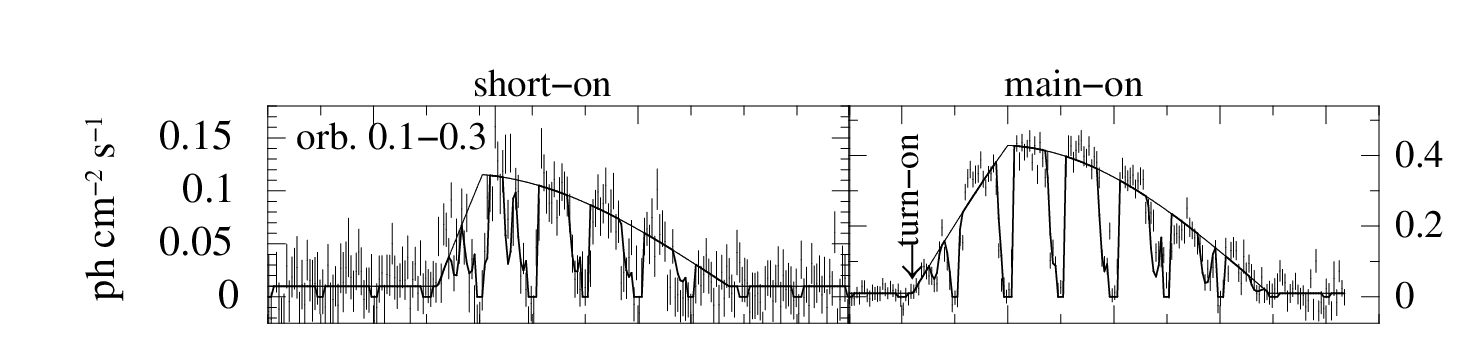}
 \includegraphics[width=160mm]
{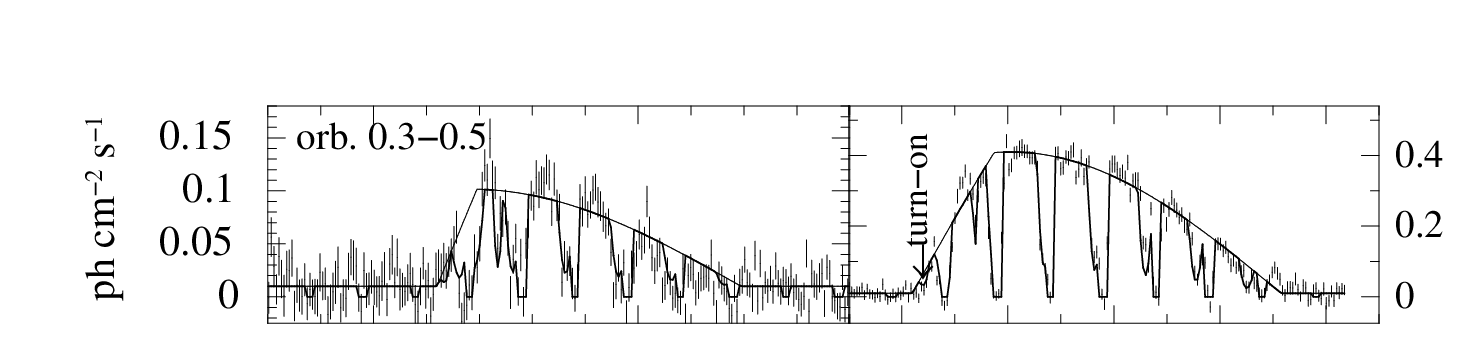}
  \includegraphics[width=160mm]
{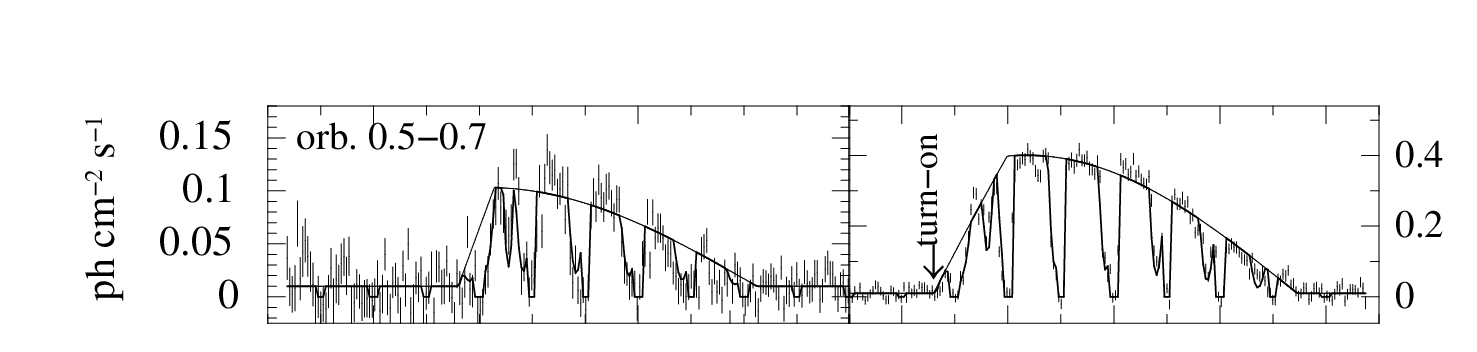}
\includegraphics[width=160mm]
{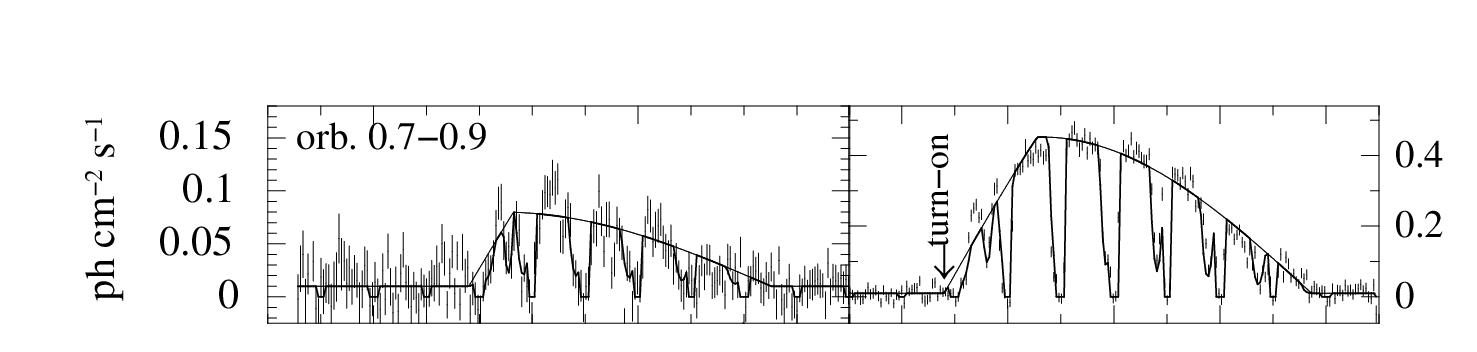}
\includegraphics[width=160mm]
{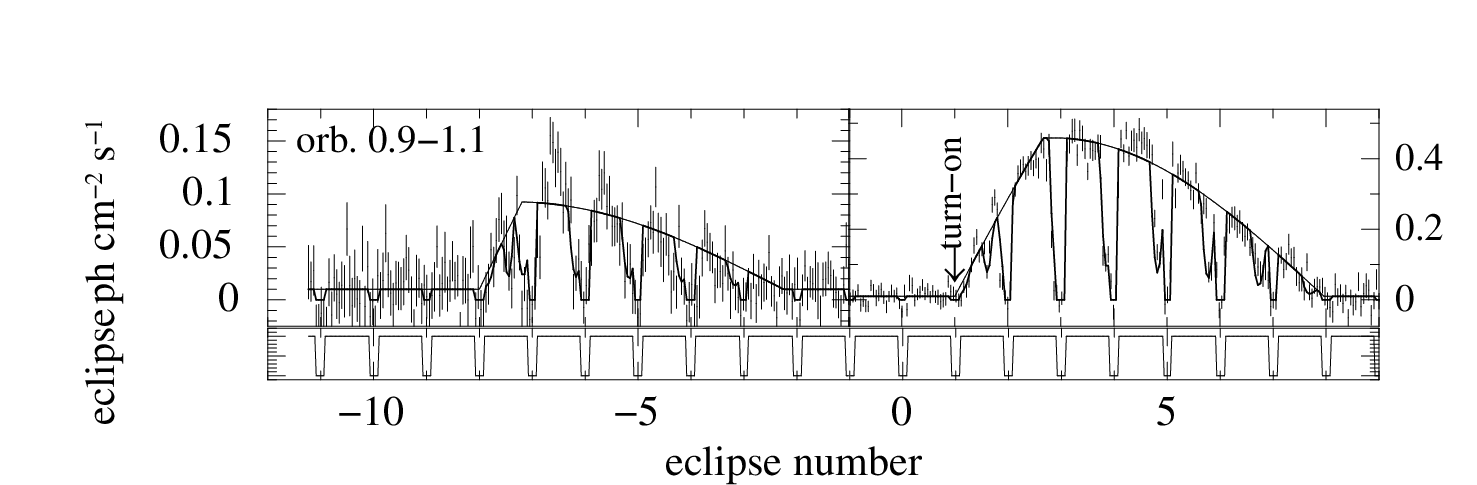}
 \end{center}
 \caption
 {The 35-d light curves are aligned with the eclipse number.
 The eclipses are numbered so that eclipse number 0 occurs just before the turn-on.
 The 35-day cycle is almost 20.5 orbital periods.
 Thus, orbital number, e.g., $-11.5$ -- $+9.0$, is one 35-d cycle.
 In main-on, pre-eclipse dips are apparent in the decaying part of the main-on.
 The pre-eclipse dip comes earlier and earlier. The period is 1.6 days, which is the beat of the orbital period ($P_{\rm orb}$) and the 35-d period ($P_{35}$).
 Also, in the short-on, the pre-eclipse dips exist in the decaying part of the short-on.
 However, in the short-on, the pre-eclipse dips always appear at the same orbital phase. It repeats
with the orbital period.
 {Alt text: five panels showing the light curves and the best-fit results of the model described in the text.
}
}
 \label{shortmain}
\end{figure*}

On the other hand, 
the pre-eclipse dip in the short-on repeats
with the orbital period itself.
This would be the first notice
about the period of pre-eclipse dip in the short-on.
To clearly show the results, the 35-d light curves aligned with the orbital phase is shown
in figure~\ref{shortmain}.
In this figure, using the data of $\phi_{\rm orb, turn-on}$=0.0 (orb.phs. $0.9-1.1$),
we folded the light curves after aligning the eclipse center to orbital phase 1.0.
This procedure introduces a smearing of the 35-day cycle profile by approximately
$\pm 0.1 P_{\rm orb}$. 
However, because $P_{35}$ is much longer than $P_{\rm orb}$, we judged that the overall shape of the 35-day cycle is only minimally affected.
The number of data sets combined at each \textcolor{black}{orbital} phase is listed
in table~\ref{phase-num}.
Most of these data sets (approximately 90\%) also cover the whole short-on state.
The 35-day cycle was divided into 420 phase bins.
The eclipses are numbered such that the one just before the turn-on is designated as eclipse number 0.  
When the $\phi_{\rm orb, turn-on}$ is 0.0 (orb.phs. $0.9-1.1$), one before the turn-on was chosen as eclipse number 0, not the one at the turn-on instant.

The double peak structure in the beginning part of the main-on always appears between the eclipse numbers 1 and 2.
The double peak is modeled as the 0.7dip,
which appears only at this orbit,
but not persistently.
The existence and depth varied on the 35-d cycle
(table~\ref{ton1} and \ref{ton2} in Appendix).
The double peak in the short-on appears between
the eclipse number $-8$ and $-7$.
The 35-day cycle corresponds to approximately 20.5 orbital periods.
Thus, orbital number, e.g., $-11.5$ -- $+9.0$,
is one 35-d cycle.
When the $\phi_{\rm orb, turn-on}$ is 0.0 (orb.phs. $0.9-1.1$), it is the same as that of 0.0. 
In main-on, pre-eclipse dips are apparent in the decaying part of the main-on.
The pre-eclipse dip comes earlier and earlier.
In the short-on state, although pre-eclipse dips also occur during the decay \textcolor{black}{part}, they consistently appear at the same orbital phase.

The total flux ($F$) is as follows.
\begin{equation}
F = (N_{\rm orm} F_{35} +0.01)
\ f_{\rm orb,ecl}\ 
\ f_{\rm orb,pdip} 
\ f_{\rm orb,dip7} 
\ f_{\rm orb,dip2}.
\label{eq9}
\end{equation}
Here, 0.01 photon s$^{-1}$ cm$^{-2}$ in 2--20 keV = 3~mCrab is the flux of the low state.
$N_{\rm orm}$ is the normalization of the fitting parameter, which is usually set to 1 and is used later in the fitting of an individual cycle in section 3.3. 
$f_{\rm orb,pdip}$, 
$f_{\rm orb,dip7}$, and 
$f_{\rm orb,dip2}$ are defined for the main-on and the short-on, separately.

\subsection{Fitting results by model parameter determined from each orbital phase}

Next, since these orbital-phase features, such as eclipses and dips, shift independently with the 35-day phase, all of the data cannot be folded into a single waveform. 
The turn-on orbital phases were divided into five intervals
(0.1--0.3, 0.3--0.5, 0.5--0.7, 0.7--0.9, and 0.9--1.1),
and folded in each interval.
Still, there is an orbital phase difference of 0.2 within each interval.
Therefore the turn-on time was shifted so as the eclipse times agrees
at the center of the interval, for example, at 0.2 in the case of 0.1--0.3. 
Then, the eclipse and dip structures are reconstructed sharply by the folding.

\begin{figure*}
\begin{center}
 \includegraphics[width=160mm]{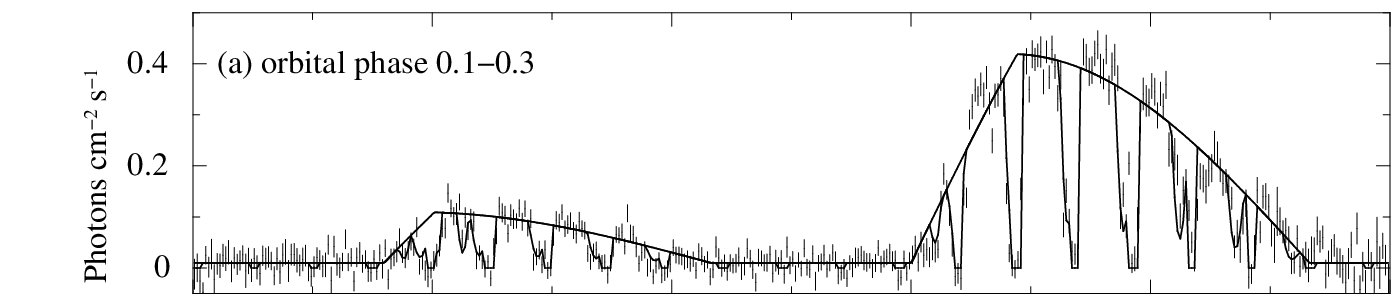}
 \includegraphics[width=160mm]{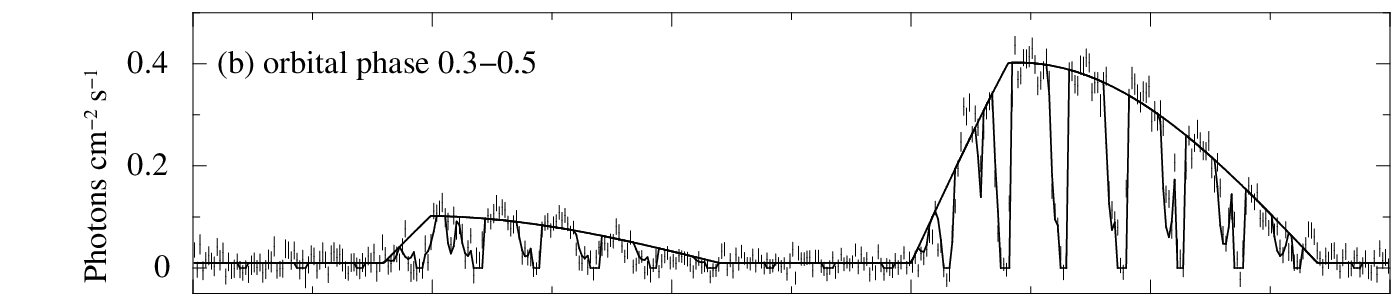}
 \includegraphics[width=160mm]{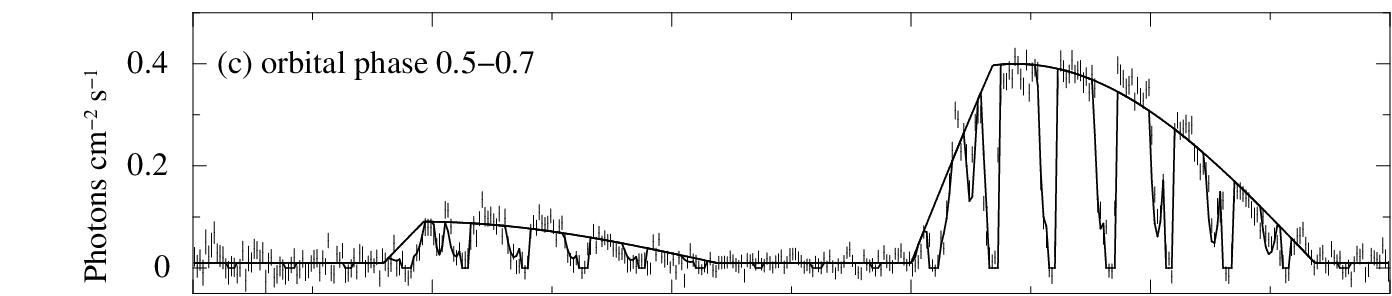}
 \includegraphics[width=160mm]{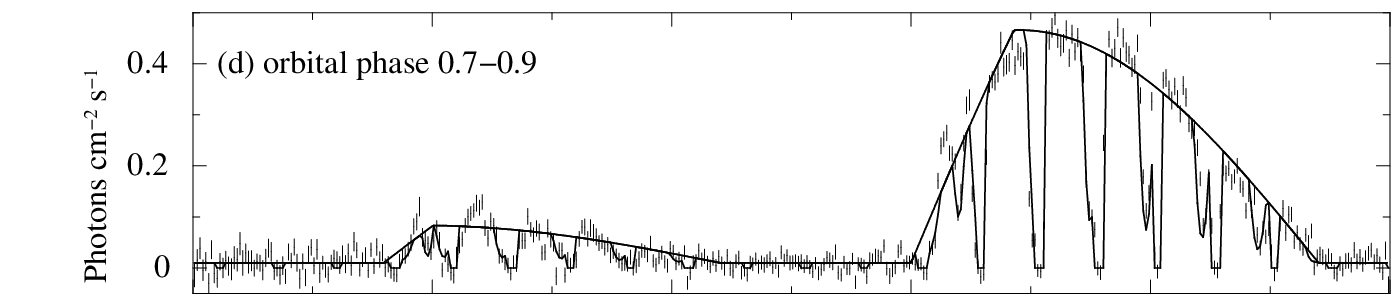}
 \includegraphics[width=160mm]{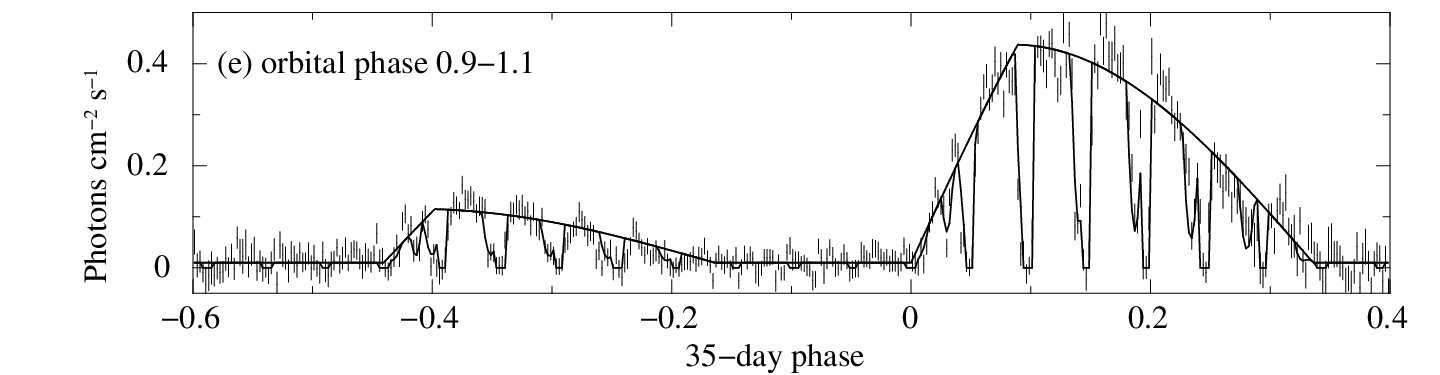}
 \end{center}
 \caption
 {The light curve is divided into five \textcolor{black}{orbital} phase intervals of 
 (a) 0.1--0.3, (b) 0.3--0.5, (c) 0.5--0.7, (d) 0.7--0.9, and (e) 0.9--1.1,
 fitted with the model of parameters in table~\ref{4fitpara}.
\textcolor{black}{Electric data are available at https://maxi.riken.jp/plot/herx1\_2026/fig7/ .}
 {Alt text: five panels showing the light curves and the best-fit results of the model described in the text.}
 }
 \label{fitmodel}
\end{figure*}

Then fitting the folded light curve with four parameters 
($A_{\rm out}$, $A_{\rm in}$, $\theta_{\rm diff}$, and $R$)
was performed in each interval. 
The results are in table~\ref{4fitpara} and figure~\ref{fitmodel}.

Here we used the continuous data, which includes a turn-on, i.e.
where the 35-day phase is from $-0.6$ to $+0.4$.
Not all the data sets included the whole span.
The data, which includes the short-on,
were 76 out of the total 95 data.
Similarly, the data that includes the whole main-on was 80 out of the total 95 data.
So the whole curve of the 35-day cycles is well reproduced from the short-on to the main-on.

Next, in order to determined turn-on time,
we chose the only the main-on data, that is, between
$t_0-5$ d ($-0.14 P_{35}$) and 
$t_0+12$ d ($+0.35 P_{35}$),
and fit the data with the model.
Here, $R$ is fixed to the average values of the fitting results in the range of $-0.6P_{35}$ --  $+0.4P_{35}$,
because the ratio cannot determined for fitting the only data of the main-on. 

\renewcommand{\arraystretch}{0.75}
\begin{table}
  \tbl
  {Four parameters in the 35-day light curve $F_{35}$
($A_{\rm out}, A_{\rm in}$, $\theta_{\rm diff}$, $R$)
determined for each phase interval.}
{
 \begin{tabular}{cccccc}
    \hline
        \noalign{\vskip3pt} 
    \multicolumn{6}{l}{\tt (a) Whole curve : $-0.6P_{35}$ --  $+0.4P_{35}$} \\
        \noalign{\vskip3pt} 
    \hline
    \noalign{\vskip3pt} 
      {\tt Orb.~phs. } & {\tt $A_{\rm out}$}  & {\tt $A_{\rm in}$} & {\tt $\theta_{\rm diff}$} & {\tt $R$} & $\chi^2_\nu$ \\
      \noalign{\vskip3pt} 
    \hline
    \noalign{\vskip3pt} 
    0.1 -- 0.3 & $0.74\pm0.01$ & $0.40\pm0.01$ & $63\pm1$ & $0.27\pm0.01$ & 2.2 \\
    0.3 -- 0.5 & $0.90\pm0.01$ & $0.41\pm0.01$ & $56\pm1$ & $0.24\pm0.01$ & 3.4 \\
    0.5 -- 0.7 & $0.91\pm0.02$ & $0.39\pm0.01$ & $60\pm1$ & $0.23\pm0.01$ & 3.6 \\
    0.7 -- 0.9 & $0.86\pm0.01$ & $0.44\pm0.01$ & $58\pm1$ & $0.15\pm0.01$ & 3.9 \\
    0.9 -- 1.1 & $0.91\pm0.01$ & $0.45\pm0.01$ & $57\pm1$ & $0.20\pm0.01$ & 2.2 \\
        \noalign{\vskip3pt} 
    \hline
       \noalign{\vskip3pt} 
    average   & 0.86 & 0.42 & 59 & 0.22 & -- \\
        \noalign{\vskip3pt} 
\hline
    \noalign{\vskip3pt} 
\multicolumn{6}{l}{\tt (b) Main-on only : $-0.14P_{35}$ --  $+0.35P_{35}$} \\ 
    \noalign{\vskip3pt} 
    \hline
    \noalign{\vskip3pt} 
      {\tt Orb.~phs. } & {\tt $A_{\rm out}$}  & {\tt $A_{\rm in}$} & {\tt $\theta_{\rm diff}$} & {\tt $R$} & $\chi^2_\nu$ \\
      \noalign{\vskip3pt} 
    \hline
    \noalign{\vskip3pt} 
0.1 -- 0.3 & $0.74\pm0.02$ & $0.40\pm0.01$ & $63\pm1$ & 0.22\footnotemark[$*$] & 1.4 \\
0.3 -- 0.5 & $0.90\pm0.02$ & $0.40\pm0.01$ & $55\pm1$ & 0.22\footnotemark[$*$] & 2.5 \\
0.5 -- 0.7 & $0.91\pm0.02$ & $0.38\pm0.01$ & $59\pm1$ & 0.22\footnotemark[$*$] & 2.7 \\
0.7 -- 0.9 & $0.86\pm0.02$ & $0.44\pm0.01$ & $58\pm1$ & 0.22\footnotemark[$*$] & 3.2 \\
0.9 -- 1.1 & $0.91\pm0.02$ & $0.45\pm0.01$ & $57\pm1$ & 0.22\footnotemark[$*$] & 1.5 \\
    \noalign{\vskip3pt} 
    \hline
       \noalign{\vskip3pt} 
average & 0.86 & 0.41 &  58 &  0.22\footnotemark[$*$]  & -- \\ 
    \hline
 \end{tabular}
}
\begin{tabnote}
\footnotemark[$*$] 
$R$ in (b) is fixed to the average values of the fitting results in (a). In fact, because $R$ works for the short-on and the short-on is not included in the fitting (b), the value of $R$ does not affect.\\
Here, $N_{\rm orm}$ parameter in equation (\ref{eq9}) is set to 1.\\
In the fitting to determine the turn-on time for each 35-d cycle the parameters are fix to the average values.
Instead, $N_{\rm orm}$ parameter is set free.
\\ 
The errors are one-parameter errors.
We write them as a rough estimate,
because some of the $\chi^2_{\nu}$ are larger than 2.
\end{tabnote}
\label{4fitpara}
\end{table}
\renewcommand{\arraystretch}{1}

\subsection{Results derived from the model fitting}

\begin{figure*}
\begin{center}
\includegraphics[width=73mm]{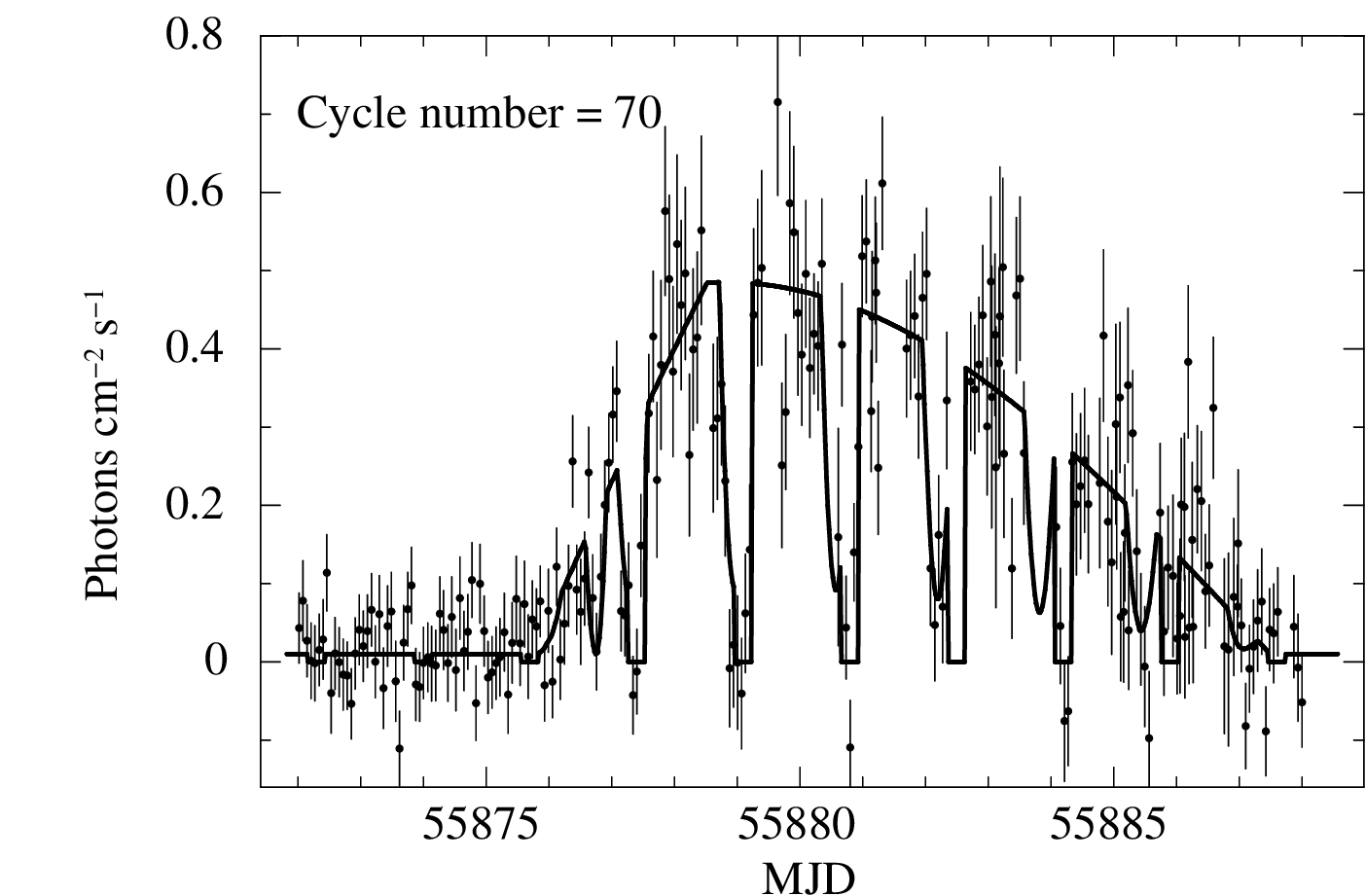}
\includegraphics[width=80mm]{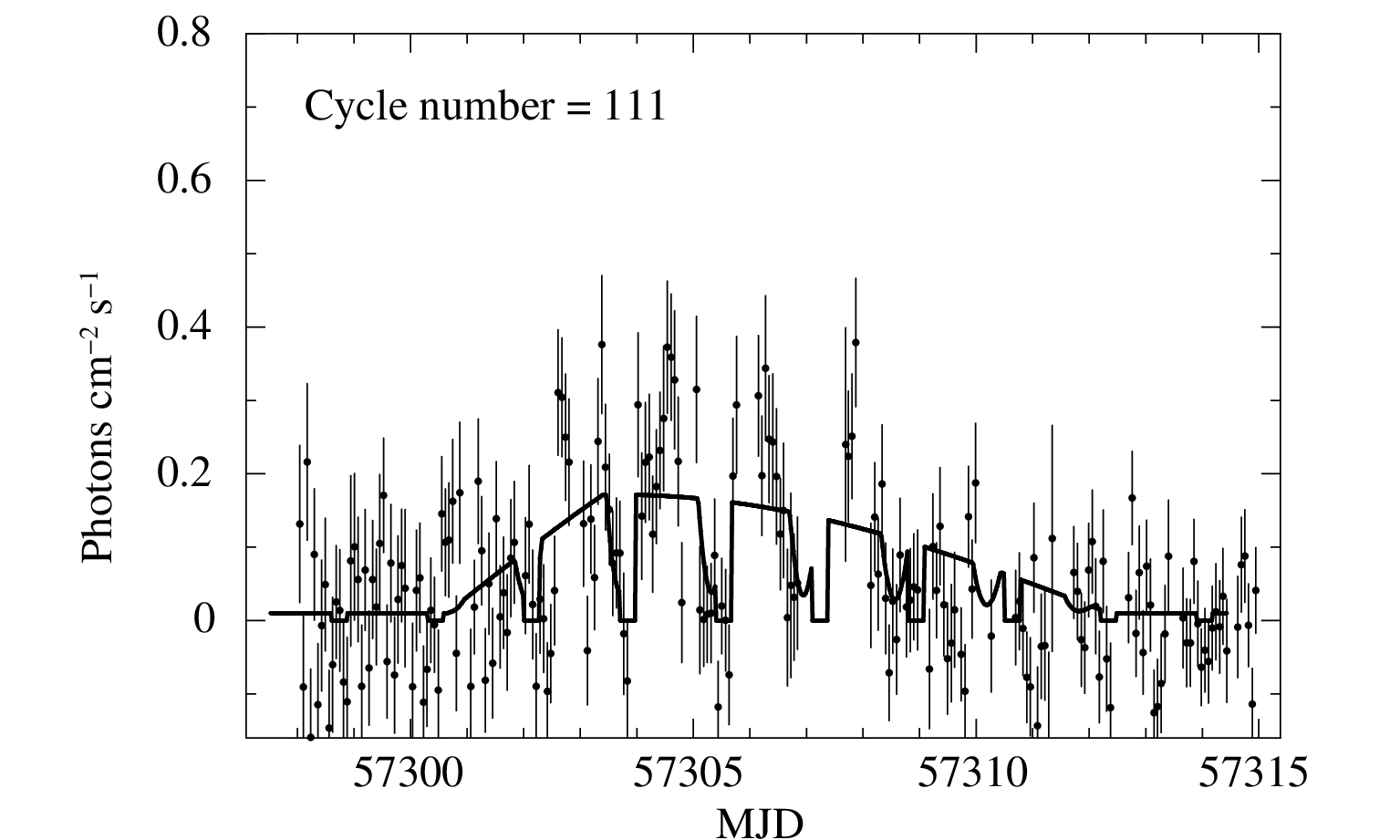}
 \end{center}
 \caption{
 An example of a light curve around main-on fitted with the model for the cycle numbers 70 and 111. 
 The former was with typical intensity, while the latter was in the "dim state".
{Alt text: Two panels showing the light curves and the best-fit results of the model described in the text.
}
 }
 \label{samplefit}
\end{figure*}

\begin{figure}
\begin{center}
\includegraphics[width=45mm]{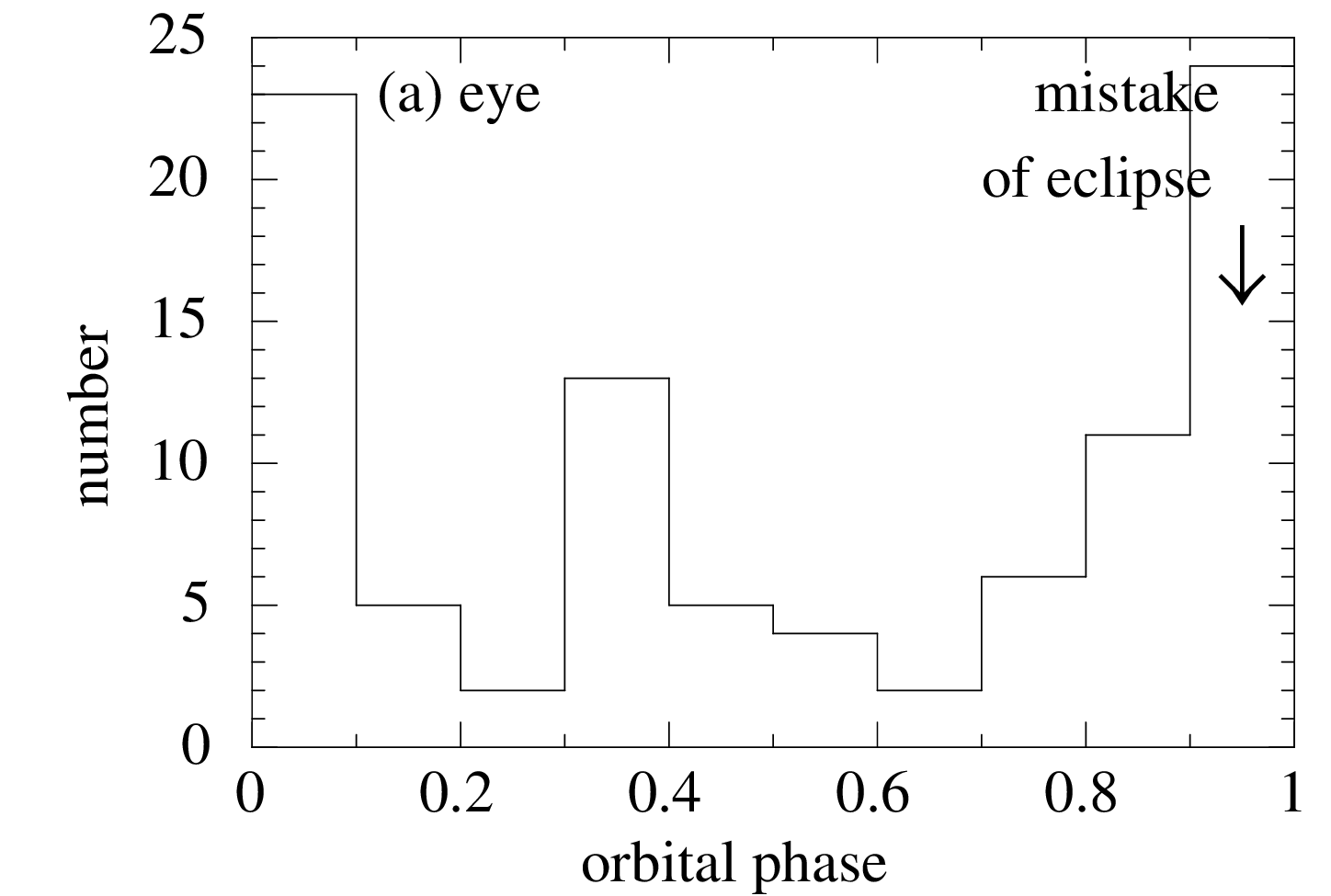}
\includegraphics[width=45mm]{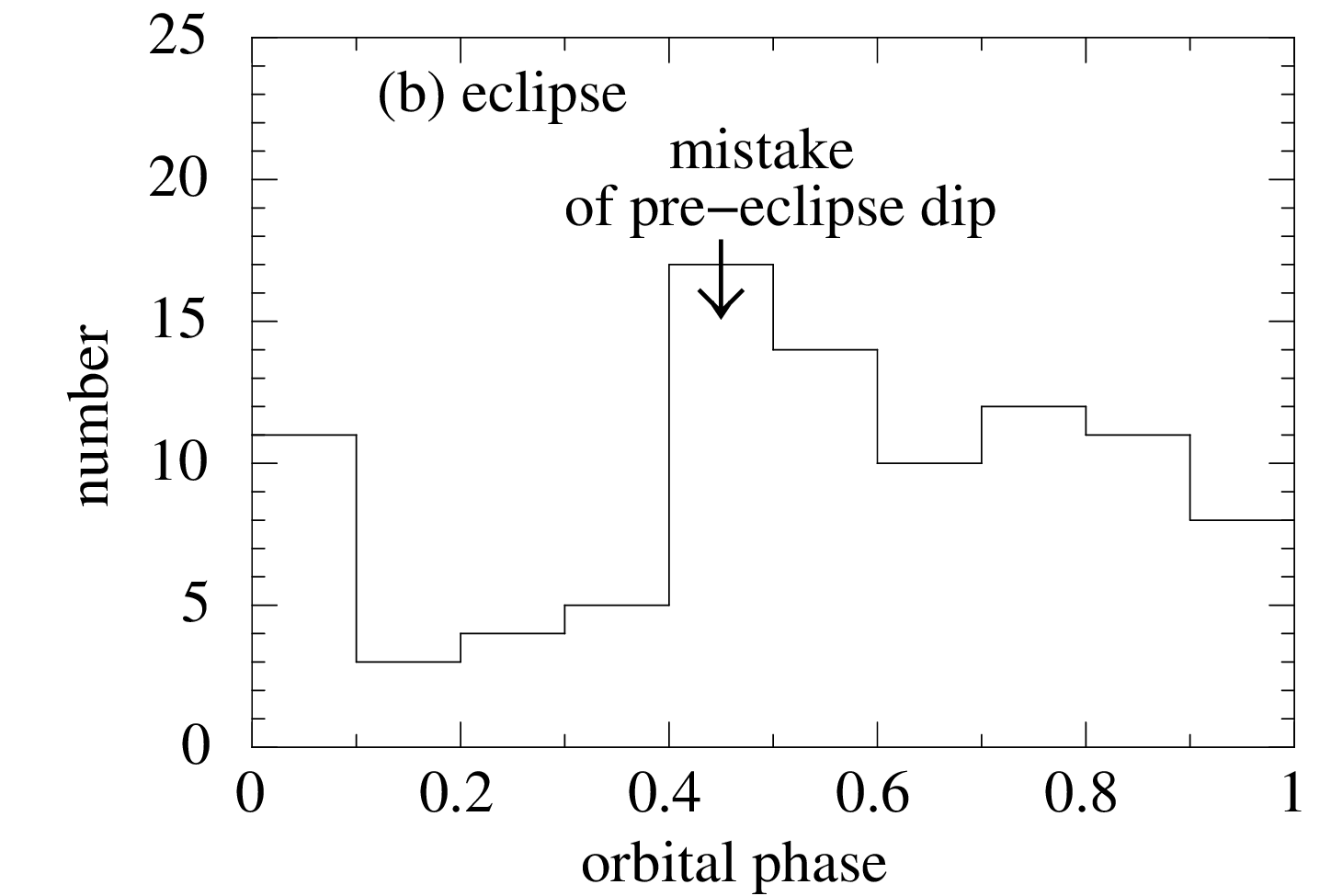}
\includegraphics[width=45mm]{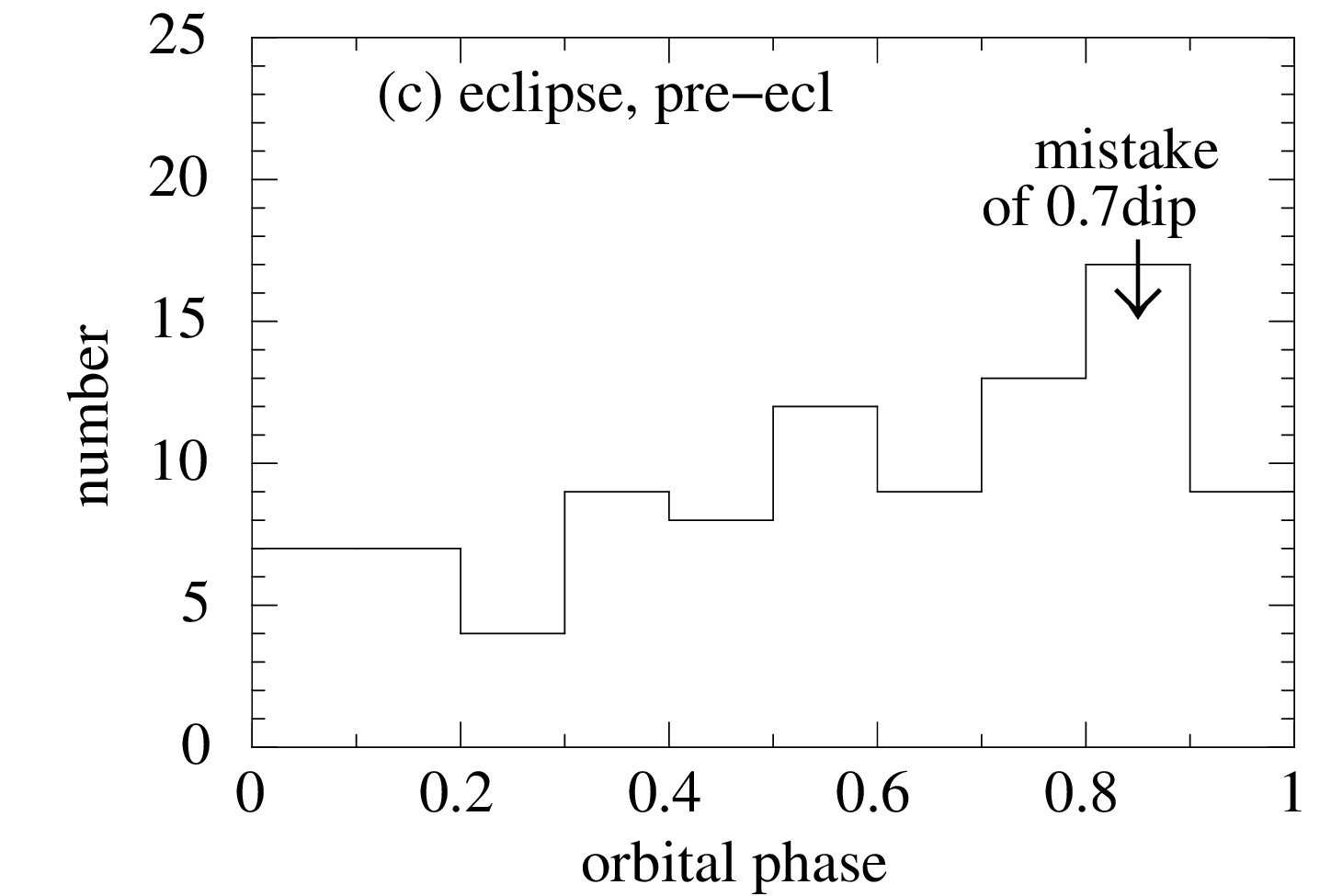}
\includegraphics[width=45mm]{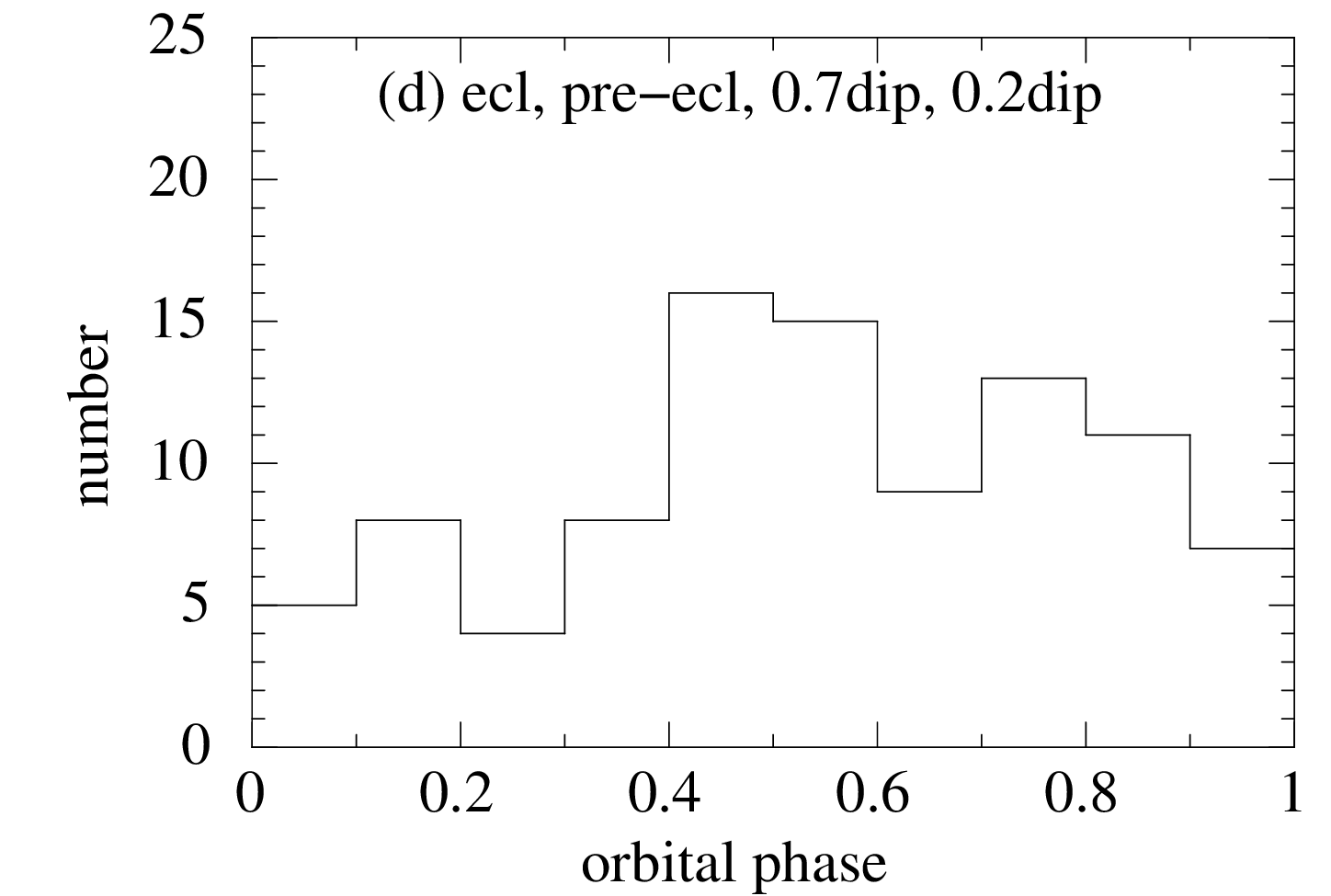}
 \end{center}
 \caption{
 \textcolor{black}{
 Number distributions
 of the orbital phase of turn-on.
 (a) shows the turn-on times determined by eye (constant threshold at the flux of $\sim$ 0.1 photon cm$^{-2}$ s$^{-1}$).
(b) includes the eclipse.
(c)additionally includes the pre-eclipse dip.
(d) includes all four model components of eclipse, pre-eclipse dip, 0.7 dip, and 0.2dip.}
  {Alt text: Histograms of the distribution}
 }
 \label{histo}
\end{figure}

To determine the turn-on times of the 35-day cycle, we chose the data that include several days around the turn-on time.
We first determined the turn-on times by eye using the scan light curve.
Next, we chose the data between
$t_0-5$ d ($-0.14 P_{35}$) and 
$t_0+12$ d ($+0.35 P_{35}$),
and fit the data with the model for the main-on.
The parameters are fixed to the average values of the fitting results in the range
of $-0.6P_{35}$ --  $+0.4P_{35}$ in table~\ref{4fitpara}.
The norm and turn-on time are set free.
The obtained turn-on times, \textcolor{black}{orbital} phases, and $N_{\rm orm}$ is listed in table~\ref{ton1} and table~\ref{ton2} in the Appendix.
The whole 17 days of data are not always available,
but all the data sets
are good enough to determine the parameters.
Figure~\ref{samplefit} presents an example (cycle numbers 70 and 111) of
the model-fitted light curve around main-on.
Note that the 0.7dip was applied only when there was a feature in the fitting residuals.
The 35-d cycles with 0.7dip are marked in table~\ref{ton1} and table~\ref{ton2}.
There are three levels for 0.7dip, i.e., none, half, and full.
The histogram of the orbital phases of turn-on is shown in figure~\ref{histo}.

Here, we summarized the three results from model fitting:
(1) the distribution of orbital phase of turn-on time,
(2) the variation of the 35-day period, and
(3) the "dim state."

\begin{figure}
\begin{center}
\includegraphics[width=80mm]{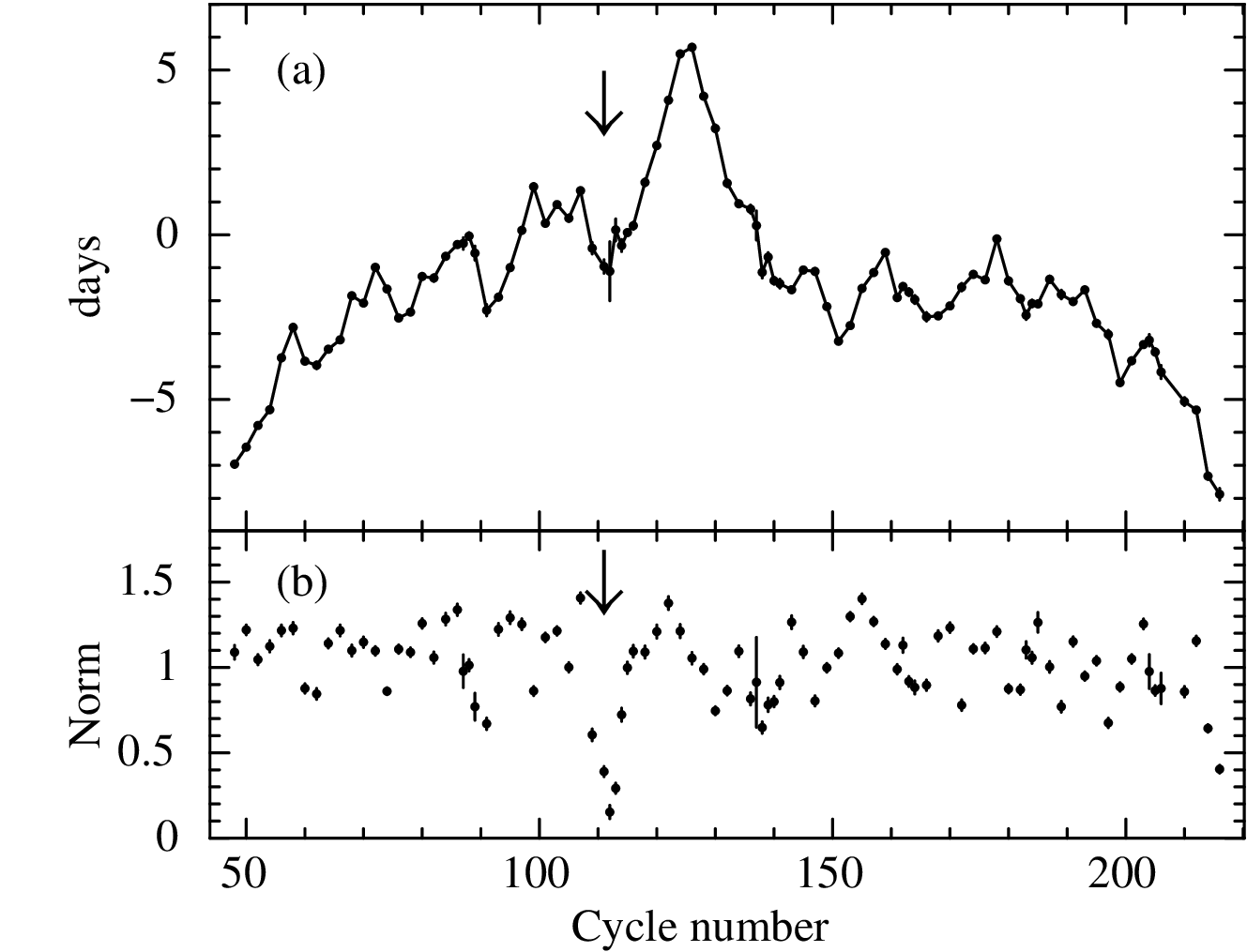}
\end{center}
\caption{
(a) The residuals of the turn-on MJD determined from the fitting to the expected turn-on MJD by assuming a constant 35-day period (34.726 days), plotted against cycle number.
(b) Normalization parameter $N_{\rm orn}$, representing the observed flux to the averaged light curve,
as a function of cycle number. 
In both panels, arrows indicate the cycle number 111.
{Alt text: Line graph and model-calculated normalized values.}
}
\label{zansa}
\end{figure}

\begin{figure}
\begin{center}
\includegraphics[width=43mm]{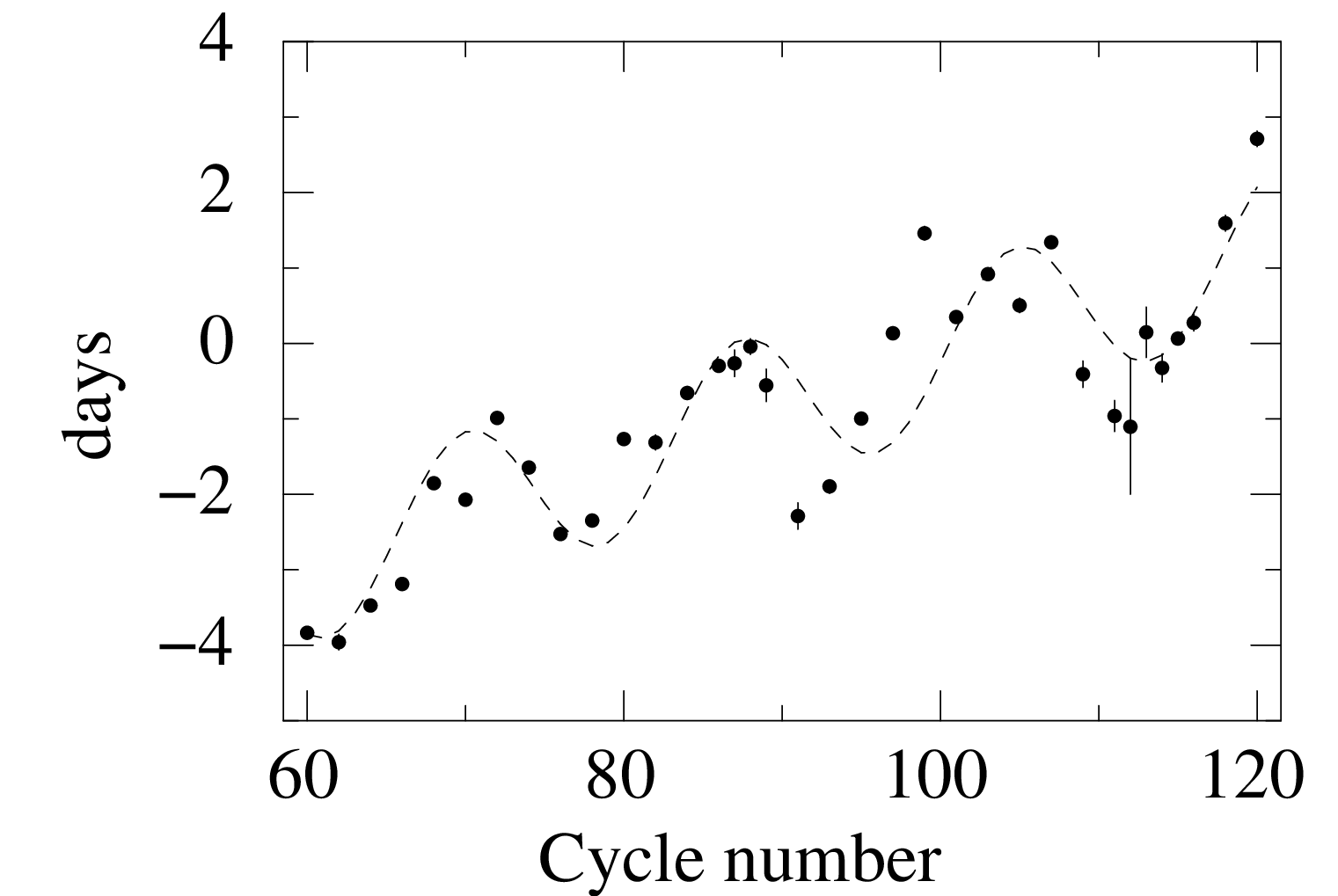}
\includegraphics[width=41mm]{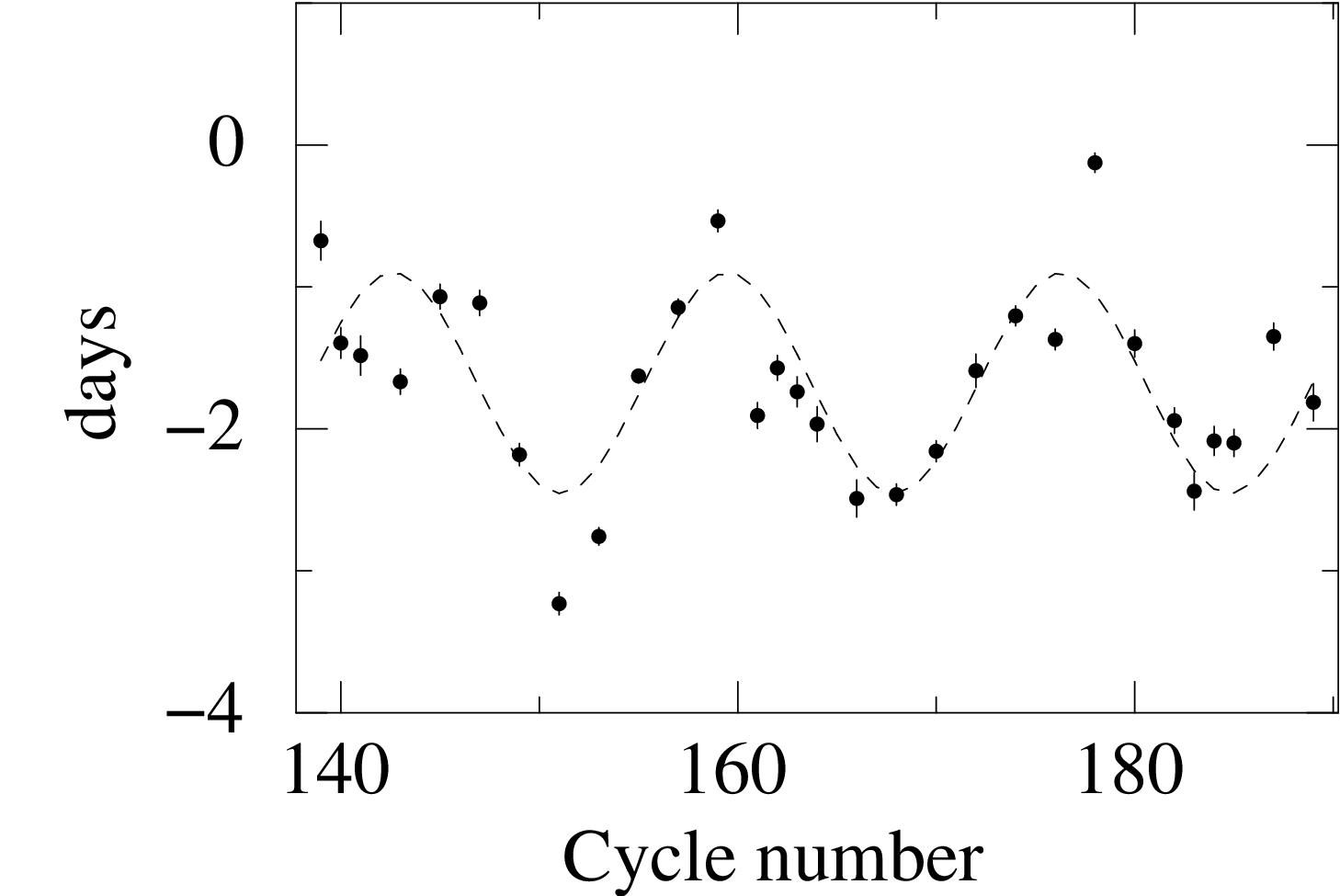}
\end{center}
\caption{Results of fitting for the residuals with a sinusoidal and linear model: the left panel shows cycle numbers 60--120, and the right panel shows cycle numbers 139--189.
{Alt text: Two line graphs showing the best-fit results of the model described in the text.}
}
\label{zansa2}
\end{figure}

\begin{description}

\item[(1)]
The histograms of the orbital phases
of turn-on in various models are shown
in figure~\ref{histo}.

\textcolor{black}
{
Panel (a) is when determined by eye, that is by
a constant threshold at the flux of $\sim$ 0.1 photon cm$^{-2}$ s$^{-1}$.
The concentration at orbital phase 0 is
due to the eclipse.
Panel (b) is when fitted by F35 with eclipse.
The concentration at orbital phase 0 disappeared. The concentration at 
orbital phase 0.5
would be due to pre-eclipse dip.
Panel (c) is that when F35 with eclipse and 
pre-eclipse dip were applied.
Although the distribution became almost flat,
the concentration at 
orbital phase 0.8
would be due to 0.7dip.
Panel (d) is our result, when all the four
components (eclipse, pre-eclipse dip, 0.7dip, and 0.2dip) are applied.
The distribution is not completely flat.
It has two small peaks at orbital phase 0.5 and 0.8.
Generally speaking, it is as flat as panel (c).
The accurate estimation of the turn-on time 
by adding 0.7dip and 0.2dip would not improve the distribution much.
In other words, the most efficient effect 
is the fitting of the overall shape of the main-on with the eclipse and pre-eclipse dip.
In this respect, the periods of the 35-day cycle estimated 
by Leahy and Inga (2010) by fitting the template of overall curve
of the Swift/BAT light curves would be reliable.
Some reasons for that 
the distribution in panel (d) is not completely flat
are considered below.
}

There are two periods by chance, which
have similar periods of 35 days.
One is the orbital period of 1.70 days.
The 35-day period of 34.726 days is close to 20.5 times the orbital cycle (= 34.85 days).
Movement of the MAXI scan poles due to the precession of the ISS orbital plane has a period of 72 days \citep{Mihara2022}.
The coverage of the northern sky around Her~X-1 is as small as 65~\% due to the outage of the left-side cameras.
72~days is about twice the 35~day cycle.
So if MAXI observed a turn-on at a cycle number,
the turn-on in the next cycle number tends to fall in an absence of the observation.
So the observations are, for example,
only even numbers, as seen in table~\ref{ton1} and ~table~\ref{ton2} in the Appendix.
All of these conclude that
if the turn-on of the first MAXI observation occurs at the \textcolor{black}{orbital} phase 0.2,
the next one \textcolor{black}{at 69.7 days (= 41 orbital periods)} later also occurs at the phase 0.2, and so on.
Of course, since these periods (35-day cycle, Her X-1 orbit, and ISS precession) are not exactly in a multiple relation,
the relative phase drifts with time.
However, the MAXI observations of the 16-year period with 168-cycle spans do not seem to be long enough 
for the three cycles to be considered completely random for each other.
This effect would affect the distribution of the histogram in figure~\ref{histo}.
From this figure, we could not conclude that the turn-on phase is independent of the orbital phase.

\item[(2)]
To examine whether the 35-day period is constant or not, we calculated the residuals between two values: the turn-on MJD determined from the fitting described above, and the expected turn-on MJD obtained by assuming a constant 35-day period of 34.726 days.
A residual curve was constructed with cycle number on the horizontal axis in figure~\ref{zansa}a.
The residual curve shown in figure~\ref{zansa}a exhibits
an upward trend between the cycle numbers 60--120, while it remains nearly constant between 139--189, and then declines after 200.
Moreover, the curve suggests a sinusoidal modulation in addition to the above tendency.
We performed the fitting with a sinusoidal and linear model for the residual divided into cycle numbers 60--120 and 139--189.
The fitting results are shown in table~\ref{3zansapara} and figure~\ref{zansa2}.
In these results, for cycle number 60--120,
the average 35-day period is 34.781 days, which is longer than 34.726 days.
For cycle numbers 139--189,
the 35-day period is constant at 34.726 days.
The period of sinusoidal modulation is about 17 cycles$=590$ days for both spans.

We also investigate the relation between
35-day cycle length and flux (figure~\ref{length}).
As shown in table \ref{ton1} and \ref{ton2} in the Appendix, the turn-on MJDs obtained from the model fitting are not continuous.
For the intervals where data are missing,
we assumed that the 35-day cycle continued with a constant period and determined the cycle length accordingly.
The normalizations derived from the model are adopted as the flux.
The correlation between 35-day cycle length and flux, as shown in figure~\ref{length}, is similar to the result of
Leahy and Igna (2010), although it is not clear
whether there is a positive correlation between 35-day cycle length and flux.

\item[(3)]
To investigate the "dim state," we plotted the model parameter $N_{\rm orm}$ against cycle number
in figure~\ref{zansa}b. 
The result shows that around cycle number 111, 
the $N_{\rm orm}$ becomes small, indicating that the overall luminosity is reduced.
The fitting result of cycle number 111 is shown
in figure~\ref{samplefit}.
This part is "dim state".
During the dim state the period of the 35-day cycle became shorter.
However, this can be understood as an extension of the regular sinusoidal 
change of the 35-day period.
On the contrary, just after the dim state, 35-day period increased largely.
\end{description}

\renewcommand{\arraystretch}{0.75}
\begin{table}
  \tbl
  {Three parameters
($A$, $P$, Slope)
determined by fitting a combined sinusoidal and linear function model to the residual curves shown in figure~\ref{zansa2}.}
{
 \begin{tabular}{lccc}
    \hline\noalign{\vskip3pt} 
        Cycle number 
        & $A$\footnotemark[$*$]
        & $P$\footnotemark[$\dagger$] & Slope \footnotemark[$\ddagger$]\\
        \noalign{\vskip3pt} 
   \hline\noalign{\vskip3pt} 
60--120  & 1.05 & 17.3 & 0.070  \\ 
139--189 & 0.78 & 16.8 & --  \\
\hline
    \end{tabular}
}
    \label{tab2}
\begin{tabnote}
\footnotemark[$*$] Amplitude of sinusoidal component in day unit. \\ 
\footnotemark[$\dagger$] Period of sinusoidal component. Unit is numbers of 35-d cycle.\\
\footnotemark[$\ddagger$] Unit is day / (numbers of 35-d cycle).\\
\end{tabnote}
    \label{3zansapara}
\end{table}
\renewcommand{\arraystretch}{1}
\begin{figure}
\begin{center}
\includegraphics[width=80mm]{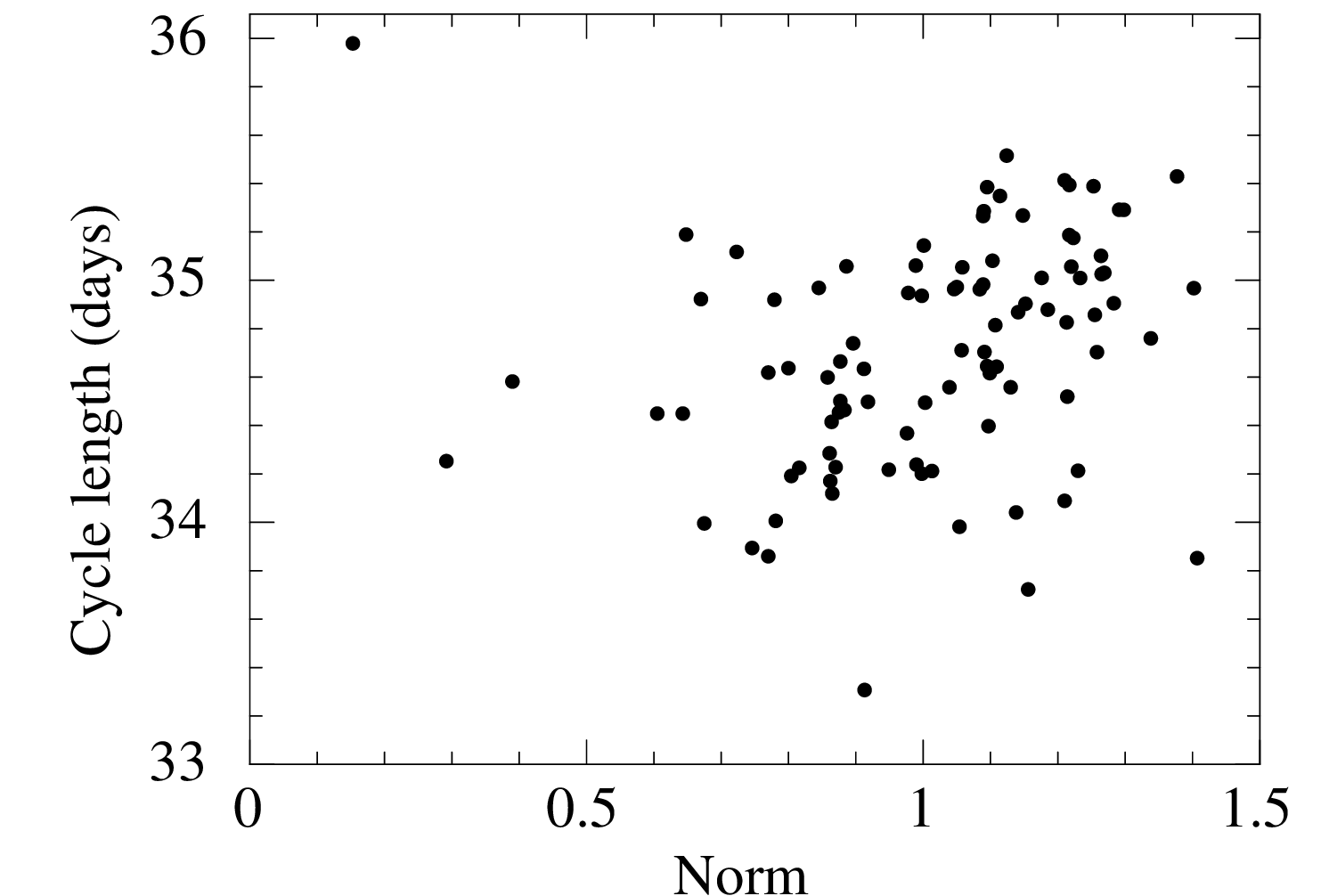}
\end{center}
\caption{35-day cycle length plotted
against the normalization parameter $N_{\rm orn}$ representing the total flux.
{Alt text: Distributions of length and norm.}
}
\label{length}
\end{figure}

\section{discussion}

We discuss the orbital phase of turn-on,
the variations of the 35 days, the "dim states,"
and dips in the main-on and the short-on.

\subsection{Interpretation of the discrete 35-day period with UHURU}
\begin{figure*}
\begin{center}
\includegraphics[width=160mm]{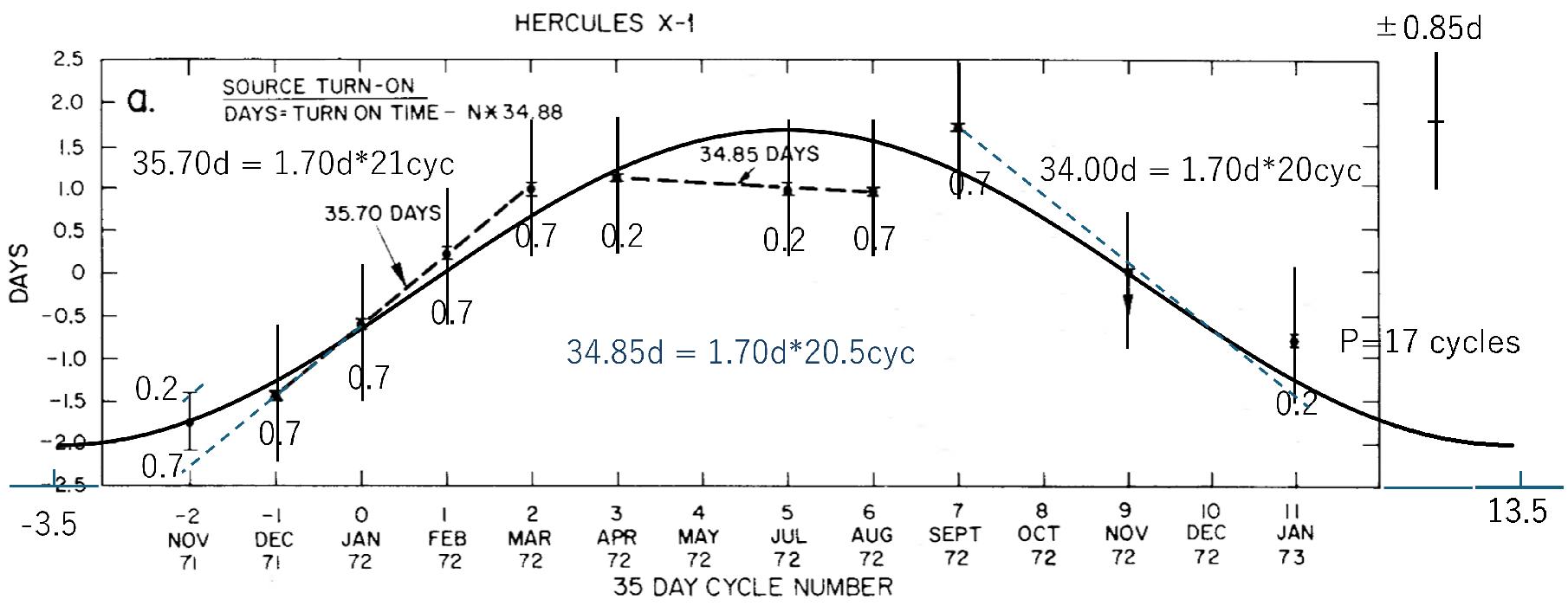}
\end{center}
\caption{
Interpretation of figure~3a in \citet{Giacconi1973} by the MAXI results.
The solid curve shows an assumed change of the 35-d period oscillating with the period of 17 times 35-d cycles.
The amplitude of the sinusoidal curve is $\pm 2$ days.
The period and amplitude were taken as similar values with figure 11 and table 3.
Broken lines are observed turn-on lines, which are digitized by the 0.2 or 0.7 dips at the turn-on.
For representing this, the vertical error bars of $\pm P_{\rm orb}/2$
were added for each data point.
The sinusoidal curve pass the error bars. 
{Alt text: Observed data and model curve.}
}
\label{gacconi}
\end{figure*}

As shown in section 3.3 (2),
the period of 35-day cycle changes sinusoidally.
Then, the discrete periods of the 35-day cycle with UHURU is understood as follows.
The period of the 35-day cycle actually changed gradually. 
In figure~3a in \citet{Giacconi1973},
it increased first, stayed constant, and then decreased.
In figure~\ref{gacconi}, our understanding from the MAXI results is overwritten on their figure~3a. 
The turn-on time was observed at the orbital phase of either 0.2 or 0.7.
At first, the period was close to 35.7 days ($=1.70\times21$). 
Then the turn-on was 
always observed in orbital phase 0.7 for the cycle $-1$, 0, 1, and 2.
The large error bar in cycle $-2$ 
hampers to determine whether the turn-on occurred at either 0.2 or 0.7.
During the cycles 2, 3, (4), 5, and 6, 
the period was close to 34.85 days ($=1.70\times20.5$),
and the turn-on came alternately
at \textcolor{black}{orbital} phase 0.7, 0.2, (0.7), 0.2, and 0.7,
where cycle 4 in parentheses was not observed.
Between cycles 6 and 7, the period could be longer.
At cycle 7, the period would have become shorter to
34.00 days ($=1.70\times20$) to explain the period
in cycle numbers 9 and 11.

Thus, the apparent discrete 35-day period was
interpreted as due to the digitization by a half-orbit of
0.85 days ($=1.70/2$) of the smooth 35-day period curve.

\subsection{Interpretation of the sinusoidal variation of the 35-day cycle length observed with MAXI/GSC}

In our results, the 35-day cycle length exhibits sinusoidal variations in addition to the sudden change of
35-day cycle length in figure~\ref{zansa}a and figure~\ref{zansa2}.
The sinusoidal periods show $\sim 590$ d
(table~\ref{3zansapara}).
The isosceles trapezoidal change of the
35-day cycle in figure \ref{foldingLC}a in 
\citet{Giacconi1973} are revealed to be the top part of a repeating
sinusoidal variation in figure~\ref{zansa}a as shown in figure~\ref{gacconi}.

The variation of the 35-day cycle is suggested to be caused by the precession of the accretion disk or ring (e.g., \cite{LeahyF2025, Inoue2019}). 
This sinusoidal variation may be associated with the
timescale over which the precession remains stable.

\subsection{The orbital phase of turn-on}
In general, the distribution of the orbital phase of turn-on would be uniform because the orbital motion and disk precession are thought to be independent. 
It is inferred that the previously reported turn-on phases, which often appeared around 0.2 and 0.7, did not actually correspond to the true turn-on, but rather to the recovery of the flux after a sharp dip.
Therefore, we adopted a model that includes dips at phases 0.2 and 0.7.
As a result, there are no turn-ons that tend to occur at orbital phases around 0.2 and 0.7.
This result is consistent with that reported by 
Leahy and Inga (2010). 
However, the observed distribution of the turn-on times in
figure~\ref{histo} looks to still depends on the orbital phase.
Since there are some confusing time scales in the MAXI observation
as discussed in section 3.3 (1),
more observations will be required to draw a firm conclusion.

\subsection{Relationship between ALS and the 35-day period}

\begin{figure}
\begin{center}
\includegraphics[width=80mm]{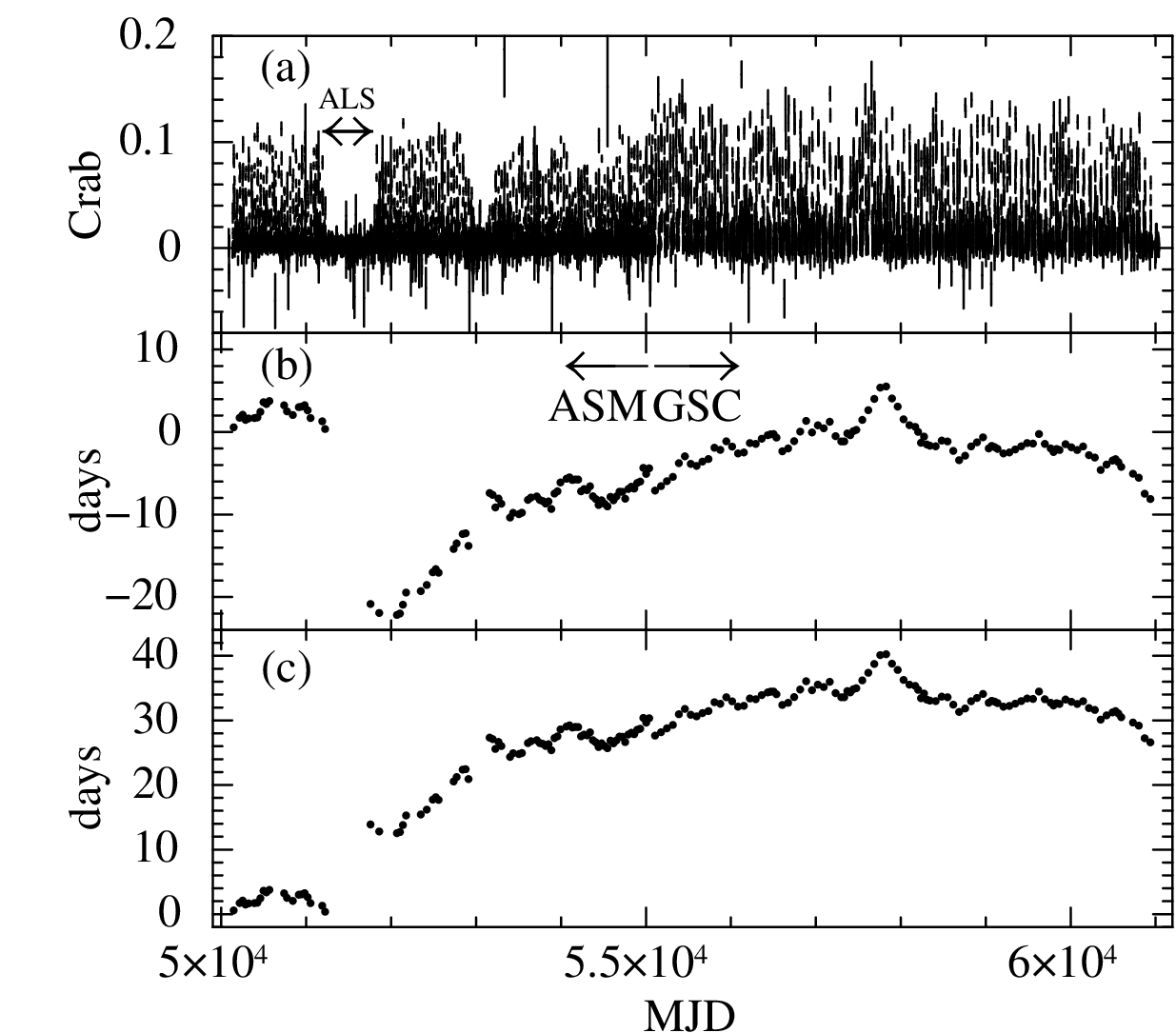}
\end{center}
\caption
{Panel (a) is the daily-averaged light curves observed by RXTE/ASM and MAXI/GSC. 
Panel (b) shows the differences between the observed and calculated values (residuals from a linear function ) plotted against MJD.
Note: the \textcolor{black}{orbital} phase definitions are different in ASM and GSC, while the linear function is common. 
It causes a gap of $-2.7$ d between ASM and GSC at MJD=55058.
Panel (c) is when the gap at MJD=51500 was treated as the turn-on
had a delay of 13~days instead of an advance of 22~days.
{Alt text: Three panels of light curve and residuals.}
}
\label{ASMGSC}
\end{figure}

Although some ALSs were observed in RXTE/ASM observation,
no similar ALS event was detected
during the MAXI/GSC observation period before the cycle number 218.
Instead, there was a low flux event, "dim state",
in which the overall flux remained below the average level.
By comparing figure~\ref{zansa}a and figure~\ref{zansa}b,
the 35-day cycle length became shorter during the dim state. 
However, this can be interpreted as the continuous sinusoidal 
period change of the 35-day cycle as discussed in Section 4.2.

Further we investigate the long-term variation of 35 days cycle
with RXTE/ASM data
(All Sky Monitor: \cite{Levine1996}) onboard 
RXTE (Rossi X-ray Timing Explorer: \cite{Bradt1993}).
The RXTE/ASM data
are obtained from the archived results provided by the RXTE-ASM teams at MIT and NASA/GSFC. 
\footnote{$<$http://xte.mit.edu/$>$.}
The RXTE/ASM data were in 2--10~keV from 1996 February to 2011 December.
It was first converted to a flux in Crab units using the nominal
relation of 1~Crab = 75~counts s$^{-1}$ for RXTE/ASM.
\footnote{$<$http://xte.mit.edu/XTE/ASM\_lc.html$>$.}
MAXI/GSC data are converted to a flux in Crab unit using the nominal
relation of 1~Crab = 3.8~photons s$^{-1}$ cm$^{-2}$
in 2--20~keV for MAXI/GSC.
\footnote{$<$http://maxi.riken.jp/top/readme.html$>$.}
Here, we have used MAXI/GSC data
for the overlapping period of
MJD = 55100--55800.
The turn-on times determined by the RXTE/ASM were adopted from Leahy and Igna (2010).

Figure~\ref{ASMGSC} (a) shows the daily-averaged light curve.
Figure~\ref{ASMGSC} (b) is
the residuals between the observed turn-on MJD and the expected turn-on MJD, which was calculated by assuming the constant 35-day period of 34.726 days.
Because there was no observation during the ALS (around MJD 51500),
three cases of the behavior of the period and phase of the 35-day cycle could be considered for the during and after the ALS :
\begin{description}
\item{1.} 
The phase of the 35-day cycle was reset by the ALS and started randomly after the ALS.
\item{2.}
The period of the 35-day cycle became short during the ALS, and the phase is reserved.
\item{3.}
The period of the 35-day cycle became long during the ALS, and the phase is reserved.
\end{description}
Case 1 would always agree with the fact.
Leahy and Igna (2010) employed case 2. 
However, considering that the turn-on phase after the observation gap was just in the middle of 35-days cycle, case 3 would also be as preferable as the case 2.


The "dim state" observed with MAXI/GSC does not match any of these cases, 
since the period of the 35-day cycle stayed in the same within the regular variation, and the phase is reserved.
This might be because the flux was not completely zero.

Just after the "dim state" with MAXI/GSC,
there was a large increase in a 35-day period during
approximately 15 cycles.
It was followed by a shorter period for
approximately 15 more cycles.
Although it is not clear whether this delay was caused by the "dim state" or not, if it was, the large negative gap of $-22$ days during the ALS with RXTE/ASM would be a positive gap of $+13$ days in reality as shown in figure~\ref{ASMGSC} (c).
In the analogy of "after the dim state" of MAXI/GSC,
case 3 would be more preferable.

\subsection{Pre-eclipse dips in the main-on and the short-on}

Pre-eclipse dip in the main-on has the periodicity of 1.6 days, which is the beat of the orbital period ($P_{\rm orb}$) and the 35-d period ($P_{35}$).
On the other hand, as shown in figure \ref{shortmain},
pre-eclipse dip in short-on always appear at the same orbital phase.
These are the results we show through model building.
In figue~\ref{shortmain},
the 35-d light curves are aligned with the orbital phase.
The eclipses are numbered so that just before the turn-on is eclipse number 0.
%
%
%
%
\section{summary}
Using MAXI/GSC scan data spanning approximately 16 years,
from 2009 to 2025,
we modeled the light curves and 
determined the turn-on times and
orbital phases of the 35-day cycle.
Here, we adopted a model that includes dips at 
\textcolor{black}{orbital}
phases 0.2 and 0.7.
As a result, there are no trends that turn-on occur at orbital phases around 0.2 and 0.7.
Our results show the sinusoidal variation for a 35-day cycle period.
The sinusoidal variations are suggested to be
associated with the instability of the accretion disk or ring. 
We also suggest that the sudden change of the 35-day cycle period is related to the geometric variations in the accretion disk.
\appendix 
\section*{Turn-on MJD and the orbital phase}

The turn-on MJD and the orbital phase obtained by the fitting 
are presented in table~\ref{ton1} and \ref{ton2} for cycle number of 48--218.

\begin{table*}

\tbl{Time and the orbital phase of the turn-on.}
{
\begin{tabular}{cccccc}
      \hline\noalign{\vskip3pt} 
n\footnotemark[$*$]  & MJD & orbital phase & Norm & 0.7dip\footnotemark[$\dagger$]  &
$\chi^2_\nu$\footnotemark[$\ddagger$] \\
\noalign{\vskip3pt} 
      \hline\noalign{\vskip3pt} 
48 & 55106.902 $\pm$ 0.101 & 0.814 $\pm$ 0.060 & 1.089 $\pm$ 0.040 & N & 1.318  \\ 
50 & 55176.867 $\pm$ 0.062 & 0.966 $\pm$ 0.036 & 1.220 $\pm$ 0.029 & H & 1.474  \\ 
52 & 55246.980 $\pm$ 0.083 & 0.205 $\pm$ 0.049 & 1.046 $\pm$ 0.030 & &   1.392  \\ 
54 & 55316.908 $\pm$ 0.087 & 0.335 $\pm$ 0.051 & 1.124 $\pm$ 0.033 & &   1.527  \\ 
56 & 55387.939 $\pm$ 0.071 & 0.114 $\pm$ 0.042 & 1.217 $\pm$ 0.032 & &   1.131  \\ 
58 & 55458.313 $\pm$ 0.095 & 0.506 $\pm$ 0.056 & 1.230 $\pm$ 0.034 & H & 1.274  \\ 
60 & 55526.739 $\pm$ 0.078 & 0.752 $\pm$ 0.046 & 0.877 $\pm$ 0.028 & &   1.346  \\ 
62 & 55596.068 $\pm$ 0.102 & 0.530 $\pm$ 0.060 & 0.845 $\pm$ 0.032 & N & 1.195  \\ 
64 & 55666.006 $\pm$ 0.069 & 0.666 $\pm$ 0.041 & 1.141 $\pm$ 0.027 & N & 1.738  \\ 
66 & 55735.743 $\pm$ 0.076 & 0.684 $\pm$ 0.044 & 1.217 $\pm$ 0.032 & N & 1.366  \\ 
68 & 55806.531 $\pm$ 0.074 & 0.320 $\pm$ 0.044 & 1.099 $\pm$ 0.033 & &   1.471  \\ 
70 & 55875.764 $\pm$ 0.069 & 0.041 $\pm$ 0.040 & 1.148 $\pm$ 0.031 & &   1.395  \\ 
72 & 55946.300 $\pm$ 0.061 & 0.528 $\pm$ 0.036 & 1.097 $\pm$ 0.026 & N & 1.531  \\ 
74 & 56015.095 $\pm$ 0.071 & 0.992 $\pm$ 0.042 & 0.861 $\pm$ 0.020 & &   1.263  \\ 
76 & 56083.666 $\pm$ 0.069 & 0.324 $\pm$ 0.040 & 1.107 $\pm$ 0.025 & &   1.711  \\ 
78 & 56153.296 $\pm$ 0.072 & 0.279 $\pm$ 0.042 & 1.089 $\pm$ 0.026 & &   1.655  \\ 
80 & 56223.828 $\pm$ 0.070 & 0.764 $\pm$ 0.041 & 1.258 $\pm$ 0.028 & H & 1.305  \\ 
82 & 56293.235 $\pm$ 0.099 & 0.587 $\pm$ 0.058 & 1.058 $\pm$ 0.033 & &   1.267  \\ 
84 & 56363.343 $\pm$ 0.085 & 0.824 $\pm$ 0.050 & 1.283 $\pm$ 0.035 & &   1.892  \\ 
86 & 56433.154 $\pm$ 0.069 & 0.884 $\pm$ 0.041 & 1.338 $\pm$ 0.034 & N & 2.090  \\ 
87 & 56467.914 $\pm$ 0.176 & 0.329 $\pm$ 0.103 & 0.978 $\pm$ 0.096 & H & 0.875  \\ 
88 & 56502.862 $\pm$ 0.103 & 0.885 $\pm$ 0.061 & 1.013 $\pm$ 0.034 & &   1.506  \\ 
89 & 56537.074 $\pm$ 0.214 & 0.008 $\pm$ 0.126 & 0.770 $\pm$ 0.079 & &   1.337  \\ 
91 & 56604.793 $\pm$ 0.174 & 0.839 $\pm$ 0.102 & 0.670 $\pm$ 0.034 & &   1.608  \\ 
93 & 56674.638 $\pm$ 0.088 & 0.920 $\pm$ 0.052 & 1.223 $\pm$ 0.035 & H & 1.156  \\ 
95 & 56744.989 $\pm$ 0.063 & 0.299 $\pm$ 0.037 & 1.291 $\pm$ 0.035 & N & 1.561  \\ 
97 & 56815.572 $\pm$ 0.073 & 0.814 $\pm$ 0.043 & 1.253 $\pm$ 0.032 & H & 1.414  \\ 
99 & 56886.350 $\pm$ 0.090 & 0.444 $\pm$ 0.053 & 0.862 $\pm$ 0.027 & N & 1.298  \\ 
101 & 56954.691 $\pm$ 0.070 & 0.640 $\pm$ 0.041 & 1.176 $\pm$ 0.026& &   1.766  \\
103 & 57024.711 $\pm$ 0.066 & 0.825 $\pm$ 0.039 & 1.214 $\pm$ 0.025& N & 1.972  \\
105 & 57093.750 $\pm$ 0.096 & 0.431 $\pm$ 0.057 & 1.001 $\pm$ 0.028& &   1.500  \\
107 & 57164.038 $\pm$ 0.065 & 0.774 $\pm$ 0.038 & 1.407 $\pm$ 0.031& N & 1.564  \\
109 & 57231.742 $\pm$ 0.174 & 0.596 $\pm$ 0.102 & 0.605 $\pm$ 0.035& &   1.074  \\
111 & 57300.640 $\pm$ 0.205 & 0.119 $\pm$ 0.121 & 0.390 $\pm$ 0.030& N & 1.411  \\
112 & 57335.222 $\pm$ 0.893 & 0.460 $\pm$ 0.525 & 0.153 $\pm$ 0.039& &   0.978  \\
113 & 57371.201 $\pm$ 0.333 & 0.622 $\pm$ 0.196 & 0.292 $\pm$ 0.030& &   1.021  \\
114 & 57405.454 $\pm$ 0.185 & 0.769 $\pm$ 0.109 & 0.723 $\pm$ 0.039& H & 1.276  \\
115 & 57440.571 $\pm$ 0.001 & 0.423 $\pm$ 0.000 & 0.998 $\pm$ 0.034& N & 1.540  \\
116 & 57475.507 $\pm$ 0.109 & 0.972 $\pm$ 0.064 & 1.095 $\pm$ 0.035& &   2.154  \\
118 & 57546.277 $\pm$ 0.104 & 0.598 $\pm$ 0.061 & 1.090 $\pm$ 0.036& H & 1.222  \\
120 & 57616.848 $\pm$ 0.102 & 0.106 $\pm$ 0.060 & 1.210 $\pm$ 0.039& &   1.285  \\
122 & 57687.674 $\pm$ 0.078 & 0.764 $\pm$ 0.046 & 1.377 $\pm$ 0.038& &   1.503  \\
124 & 57758.532 $\pm$ 0.076 & 0.441 $\pm$ 0.045 & 1.213 $\pm$ 0.039& N & 1.451  \\
126 & 57828.185 $\pm$ 0.089 & 0.409 $\pm$ 0.052 & 1.054 $\pm$ 0.034& &   1.010  \\
128 & 57896.148 $\pm$ 0.072 & 0.383 $\pm$ 0.042 & 0.990 $\pm$ 0.028& N & 1.476  \\
130 & 57964.625 $\pm$ 0.109 & 0.660 $\pm$ 0.064 & 0.746 $\pm$ 0.024& H & 1.138  \\
132 & 58032.413 $\pm$ 0.104 & 0.531 $\pm$ 0.061 & 0.864 $\pm$ 0.026& &   1.585  \\
134 & 58101.243 $\pm$ 0.083 & 0.015 $\pm$ 0.049 & 1.095 $\pm$ 0.032& &   1.387  \\
136 & 58170.534 $\pm$ 0.124 & 0.771 $\pm$ 0.073 & 0.816 $\pm$ 0.036& N & 1.121  \\
137 & 58204.759 $\pm$ 0.442 & 0.901 $\pm$ 0.260 & 0.913 $\pm$ 0.263& &   1.106  \\
138 & 58238.066 $\pm$ 0.175 & 0.491 $\pm$ 0.103 & 0.648 $\pm$ 0.034& &   1.507  \\
139 & 58273.255 $\pm$ 0.136 & 0.189 $\pm$ 0.080 & 0.781 $\pm$ 0.040& &   1.347  \\
140 & 58307.261 $\pm$ 0.108 & 0.190 $\pm$ 0.064 & 0.800 $\pm$ 0.031& &   1.501  \\
141 & 58341.898 $\pm$ 0.138 & 0.563 $\pm$ 0.081 & 0.912 $\pm$ 0.037& N & 1.200  \\
143 & 58411.166 $\pm$ 0.089 & 0.305 $\pm$ 0.053 & 1.265 $\pm$ 0.038& &   1.261  \\
145 & 58481.217 $\pm$ 0.087 & 0.507 $\pm$ 0.051 & 1.091 $\pm$ 0.034& H & 1.593  \\
147 & 58550.625 $\pm$ 0.089 & 0.331 $\pm$ 0.053 & 0.804 $\pm$ 0.030& N & 1.300  \\
149 & 58619.008 $\pm$ 0.078 & 0.552 $\pm$ 0.046 & 0.998 $\pm$ 0.026& N & 1.527  \\
151 & 58687.410 $\pm$ 0.078 & 0.785 $\pm$ 0.046 & 1.084 $\pm$ 0.026& &   1.626  \\
153 & 58757.336 $\pm$ 0.062 & 0.914 $\pm$ 0.036 & 1.298 $\pm$ 0.025& N & 1.884  \\
155 & 58827.918 $\pm$ 0.049 & 0.429 $\pm$ 0.029 & 1.402 $\pm$ 0.029& N & 1.890  \\
157 & 58897.853 $\pm$ 0.059 & 0.562 $\pm$ 0.035 & 1.269 $\pm$ 0.025& N & 1.550  \\
159 & 58967.915 $\pm$ 0.077 & 0.771 $\pm$ 0.045 & 1.138 $\pm$ 0.027& N & 1.487  \\
161 & 59035.996 $\pm$ 0.091 & 0.815 $\pm$ 0.053 & 0.989 $\pm$ 0.028& &   1.253  \\
162 & 59071.057 $\pm$ 0.088 & 0.437 $\pm$ 0.052 & 1.130 $\pm$ 0.042& N & 1.474  \\
163 & 59105.615 $\pm$ 0.106 & 0.763 $\pm$ 0.062 & 0.918 $\pm$ 0.029& H & 1.191  \\
164 & 59140.113 $\pm$ 0.123 & 0.054 $\pm$ 0.072 & 0.883 $\pm$ 0.039& &   1.052  \\
166 & 59209.041 $\pm$ 0.130 & 0.596 $\pm$ 0.076 & 0.896 $\pm$ 0.031& &   1.217  \\
168 & 59278.520 $\pm$ 0.075 & 0.462 $\pm$ 0.044 & 1.185 $\pm$ 0.031& H & 1.324  \\
\hline                                          
\end{tabular}                                   
}                                               
    \label{ton1}                                
\end{table*}                                    

\begin{table*}
  \tbl{(Continued)}
  {
 \begin{tabular}{cccccc}
     \hline\noalign{\vskip3pt} 
n\footnotemark[$*$]  & MJD & orbital phase & Norm
& 0.7dip\footnotemark[$\dagger$] & 
$\chi^2_\nu$\footnotemark[$\ddagger$]\\
\noalign{\vskip3pt} 
    \hline\noalign{\vskip3pt} 
170 & 59348.278 $\pm$ 0.074 & 0.492 $\pm$ 0.044 & 1.233 $\pm$ 0.029 &   & 1.841   \\ 
172 & 59418.297 $\pm$ 0.117 & 0.676 $\pm$ 0.069 & 0.779 $\pm$ 0.031 & N & 1.309   \\
174 & 59488.136 $\pm$ 0.070 & 0.753 $\pm$ 0.041 & 1.109 $\pm$ 0.025 & N & 1.460   \\
176 & 59557.422 $\pm$ 0.073 & 0.505 $\pm$ 0.043 & 1.114 $\pm$ 0.029 & N & 1.810   \\
178 & 59628.119 $\pm$ 0.068 & 0.088 $\pm$ 0.040 & 1.210 $\pm$ 0.029 &   & 1.516   \\
180 & 59696.297 $\pm$ 0.096 & 0.189 $\pm$ 0.057 & 0.875 $\pm$ 0.025 &   & 1.516   \\
182 & 59765.206 $\pm$ 0.090 & 0.719 $\pm$ 0.053 & 0.870 $\pm$ 0.028 &   & 1.236   \\
183 & 59799.434 $\pm$ 0.132 & 0.851 $\pm$ 0.078 & 1.103 $\pm$ 0.049 &   & 1.515   \\
184 & 59834.515 $\pm$ 0.102 & 0.485 $\pm$ 0.060 & 1.057 $\pm$ 0.033 &   & 1.732   \\
185 & 59869.226 $\pm$ 0.095 & 0.901 $\pm$ 0.056 & 1.264 $\pm$ 0.058 &   & 1.027   \\
187 & 59939.428 $\pm$ 0.095 & 0.193 $\pm$ 0.056 & 1.003 $\pm$ 0.032 & N & 1.356   \\
189 & 60008.417 $\pm$ 0.131 & 0.770 $\pm$ 0.077 & 0.770 $\pm$ 0.032 &   & 1.474   \\
191 & 60077.655 $\pm$ 0.065 & 0.494 $\pm$ 0.038 & 1.152 $\pm$ 0.028 & N & 1.555   \\
193 & 60147.461 $\pm$ 0.087 & 0.553 $\pm$ 0.051 & 0.949 $\pm$ 0.025 & H & 1.462   \\
195 & 60215.896 $\pm$ 0.083 & 0.805 $\pm$ 0.049 & 1.039 $\pm$ 0.026 &   & 1.442   \\
197 & 60285.012 $\pm$ 0.130 & 0.457 $\pm$ 0.077 & 0.675 $\pm$ 0.028 &   & 1.210   \\
199 & 60353.003 $\pm$ 0.090 & 0.448 $\pm$ 0.053 & 0.886 $\pm$ 0.025 & H & 1.422   \\
201 & 60423.118 $\pm$ 0.093 & 0.688 $\pm$ 0.054 & 1.050 $\pm$ 0.026 &   & 1.583   \\
203 & 60493.062 $\pm$ 0.069 & 0.827 $\pm$ 0.040 & 1.255 $\pm$ 0.029 &   & 2.471   \\
204 & 60527.919 $\pm$ 0.177 & 0.329 $\pm$ 0.104 & 0.976 $\pm$ 0.100 &   & 1.111   \\
205 & 60562.287 $\pm$ 0.100 & 0.543 $\pm$ 0.059 & 0.865 $\pm$ 0.029 & H & 1.097   \\
206 & 60596.406 $\pm$ 0.202 & 0.611 $\pm$ 0.119 & 0.877 $\pm$ 0.090 &   & 1.208   \\
210 & 60734.411 $\pm$ 0.124 & 0.783 $\pm$ 0.073 & 0.858 $\pm$ 0.031 & N & 1.349   \\
212 & 60803.609 $\pm$ 0.065 & 0.483 $\pm$ 0.038 & 1.156 $\pm$ 0.028 & N & 1.432   \\
214 & 60871.055 $\pm$ 0.100 & 0.153 $\pm$ 0.059 & 0.643 $\pm$ 0.022 &   & 1.285   \\
216 & 60939.954 $\pm$ 0.180 & 0.678 $\pm$ 0.106 & 0.404 $\pm$ 0.023 &   & 1.297   \\
218 \footnotemark[$\S$]                                       
    & 61008.910 $\pm$ 0.578 & 0.236 $\pm$ 0.340 & 0.123 $\pm$ 0.024 &   &   0.955  \\
\hline
\end{tabular}}
\begin{tabnote}
The errors are in 1 $\sigma$ errors.\\
\footnotemark[$*$] Cycle number \\ 
\footnotemark[$\dagger$] "N" means "no 0.7 dip" and "H" means "a half depth" in the 0.7dip model.\\  
\footnotemark[$\ddagger$] Typical degree of freedom is $\nu=250$. \\ 
\footnotemark[$\S$] In the 218 cycle, the data quality is very low because of the dim state \citep{Mihara2026}. In this analysis, we do not use this cycle. \\ 
\end{tabnote}
    \label{ton2}
\end{table*}
\renewcommand{\arraystretch}{1}



\end{document}